\documentclass[lettersize,journal]{IEEEtran}
\usepackage{makecell}
\usepackage{algorithmic}
\usepackage{algorithm}
\usepackage{array}
\usepackage[caption=false,font=normalsize,labelfont=sf,textfont=sf]{subfig}
\usepackage{bbm}
\usepackage{textcomp}
\usepackage{stfloats}
\usepackage{url}
\usepackage{verbatim}
\usepackage{graphicx}
\usepackage{cite}
\usepackage{booktabs}
\usepackage{multirow}
\usepackage{array}
\usepackage{tabularx}
\usepackage{amssymb}
\usepackage{tabularx}
\usepackage{booktabs}
\usepackage{array}
\usepackage{amssymb}
\usepackage{amsmath}
\begin{document}


\title{Implementation of AI-Based Autonomous Vehicle Platooning, Attack, and Countermeasure}





\author{
Istiak Mahmud and Ahmed Abdelhadi\\
\textit{School of Electrical Engineering \& Computer Science}\\
\textit{University of North Dakota, Grand Forks, ND, USA}\\
\{istiak.mahmud, ahmed.abdelhadi\}@und.edu
\vspace{-15pt}
}




\maketitle

\begin{abstract}
Autonomous vehicle platooning has the potential to improve traffic efficiency, roadway capacity, and driving safety through coordinated vehicle-to-vehicle cooperation. However, practical deployment requires the seamless integration of autonomous perception, reliable wireless communication, dynamic platoon management, and resilience against wireless jamming attacks. This paper presents a unified AI-enabled cyber-physical framework that integrates vision-based lane following, YOLO-based traffic-sign recognition, LiDAR-based predecessor tracking, reliable LoRa communication, dynamic platoon formation and reformation, intelligent jammer detection, and adaptive frequency hopping within a distributed embedded architecture. A lightweight Jammer-Aware Two-stream Network (JATNet) is proposed to jointly learn radio-quality and communication-reliability features for real-time wireless jammer detection. Upon persistent interference, the leader vehicle automatically performs adaptive frequency hopping to restore reliable communication while maintaining coordinated platoon operation. The proposed framework is implemented on Raspberry Pi-based autonomous robotic vehicles equipped with cameras, LiDAR sensors, RYLR896 LoRa transceivers, and an NI USRP-2901 software-defined radio for controlled wireless jamming experiments. Experimental results demonstrate reliable autonomous navigation, stable LiDAR-based predecessor tracking, successful dynamic platoon reconfiguration, accurate real-time jammer detection, and rapid communication recovery through adaptive frequency hopping. The proposed framework provides a practical, low-cost, and resilient solution for secure AI-enabled autonomous vehicle platooning.
\end{abstract}


\section{Introduction}
\subsection{Background and Motivation}

The rapid advancement of Connected and Autonomous Vehicles (CAVs) is reshaping modern Intelligent Transportation Systems (ITSs) by enabling safer, more efficient, and cooperative mobility\cite{damaj2022future,sadaf2023connected,wang2025cooperative}. Among the emerging cooperative driving technologies, autonomous vehicle platooning has attracted significant attention because it enables multiple vehicles to travel as a coordinated convoy while maintaining short inter-vehicle distances through vehicle-to-vehicle (V2V) communication and distributed control\cite{nahavandi2022autonomous,braiteh2024platooning}. By reducing aerodynamic drag, increasing roadway capacity, improving traffic flow, lowering fuel or energy consumption, and enhancing driving safety, platooning has emerged as a promising technology for next-generation intelligent transportation systems\cite{alam2015heavy,matin2022impacts,hosseinian2024sustainable}. Recent advances in artificial intelligence (AI), computer vision, embedded computing, and wireless communication have further accelerated the development of autonomous platooning systems capable of operating with minimal human intervention\cite{rezgui2020platooning,biswas2023autonomous,butt2022integration}.

A practical autonomous platoon requires the seamless integration of multiple cyber-physical subsystems that collectively perform perception, decision making, communication, and vehicle control. The leader vehicle continuously perceives the surrounding environment through onboard sensors, performs lane following and traffic-sign recognition, generates navigation commands, and disseminates these commands to follower vehicles through reliable wireless communication. Meanwhile, follower vehicles estimate the relative position of their respective preceding vehicle, regulate the inter-vehicle distance using onboard sensors, execute the received commands, and maintain stable platoon formation under dynamic traffic conditions. Consequently, autonomous platooning is not merely a perception or control problem; rather, it represents a tightly coupled cyber-physical system in which sensing, intelligence, communication, and actuation must operate cooperatively in real time to ensure safe and reliable autonomous driving\cite{jia2015survey}.

\subsection{Challenges and Research Gap}

Despite considerable advances in autonomous vehicle platooning, several
practical challenges continue to hinder its deployment in real-world
transportation systems\cite{malik2021collaborative}. One of the most critical requirements is
reliable V2V communication, which enables the
continuous exchange of navigation commands, platoon-management
information, and acknowledgment messages among platoon members.
Communication failures caused by wireless interference, packet loss,
channel fading, or intentional radio-frequency jamming can delay or
prevent the delivery of critical control commands, thereby degrading
platoon stability and potentially compromising vehicle safety.
Therefore, communication reliability has become as important as
perception and control in modern autonomous platooning systems.

Another significant challenge arises from the dynamic nature of
real-world traffic. Unlike many existing platooning systems that assume
a fixed vehicle formation, practical autonomous platoons must support
vehicles joining and leaving the platoon without interrupting normal
operation or violating safe inter-vehicle spacing. Such topology changes
require continuous updates of predecessor-following relationships,
vehicle coordination, and communication links while maintaining stable
platoon behavior.

AI has significantly improved perception tasks such
as lane detection, object recognition, and traffic-sign classification\cite{sah2025advancing}.
More recently, machine-learning (ML) techniques have also been investigated
for wireless communication monitoring and jammer detection\cite{karagiannis2018jamming}. However,
most existing approaches rely on conventional classifiers or
threshold-based methods that process communication measurements in a
uniform manner, limiting their ability to exploit the complementary
information contained in heterogeneous wireless communication features.
Moreover, intelligent jammer detection is often studied independently
from communication recovery, leaving the platoon vulnerable even after
an attack has been successfully identified.

Furthermore, existing autonomous platooning studies primarily focus on
individual aspects of the system, including perception, vehicle control,
wireless communication, cybersecurity, or platoon coordination.
Relatively few studies provide a unified embedded framework that
simultaneously integrates intelligent perception, reliable LoRa-based
communication, dynamic platoon formation and reformation,
machine-learning-based wireless jammer detection, adaptive frequency
hopping, and real-world experimental validation within a single
cyber-physical architecture. This lack of system-level integration
motivates the development of a comprehensive autonomous platooning
framework capable of simultaneously addressing perception,
communication, cybersecurity, and dynamic vehicle coordination under
realistic operating conditions.

\subsection{Overview of the Proposed Framework}

To address the aforementioned challenges, this paper proposes a unified
AI-enabled cyber-physical framework for autonomous vehicle platooning
that integrates intelligent perception, reliable LoRa-based V2V
communication, adaptive cybersecurity, and dynamic platoon management
within a distributed embedded architecture. The proposed framework
consists of a leader vehicle and multiple follower vehicles. The leader
performs vision-based lane following, traffic-sign recognition,
communication management, and wireless jammer detection, while each
follower employs LiDAR-based predecessor tracking and closed-loop
distance regulation to maintain stable platoon operation.

To improve communication resilience, the proposed framework introduces
the Jammer-Aware Two-stream Network (JATNet), which utilizes
radio-quality and communication-reliability features to identify
wireless jamming in real time. Upon persistent jammer detection, the
leader automatically initiates adaptive frequency hopping to restore
reliable communication among platoon members. Furthermore, the framework
supports autonomous vehicle joining and leaving, enabling dynamic
platoon formation and reformation without interrupting cooperative
vehicle operation. The proposed system is experimentally validated using
Raspberry Pi-based autonomous vehicles, LoRa transceivers, onboard
vision, LiDAR sensors, and an NI USRP-2901\cite{narayana2023performance} software-defined radio
jammer.


The main contributions of this paper are summarized as follows.

\begin{enumerate}

\item A unified AI-enabled cyber-physical autonomous vehicle platooning framework is proposed that seamlessly integrates vision-based lane following, YOLO-based traffic-sign recognition, LiDAR-based predecessor tracking, reliable LoRa-based vehicle-to-vehicle communication, adaptive cybersecurity, and dynamic platoon management within a distributed embedded architecture.

\item Intelligent real-time wireless jammer detection, referred to as the Jammer-Aware Two-stream Network (JATNet), is proposed for intelligent wireless jammer detection. The proposed model jointly learns radio-quality and communication-reliability representations through a reliability-guided feature-gating mechanism, enabling robust and real-time jammer classification.

\item An adaptive frequency-hopping strategy is developed to automatically restore reliable vehicle-to-vehicle communication after jammer detection, thereby minimizing communication interruption and maintaining cooperative platoon operation under intentional wireless interference.

\item A distributed platoon-management protocol is developed to support autonomous vehicle joining, leaving, formation, and reformation while preserving predecessor-following relationships, communication connectivity, and safe inter-vehicle spacing.

\item A comprehensive real-world experimental platform is developed using Raspberry Pi-based autonomous vehicles, camera modules, LiDAR sensors, LoRa transceivers, and an NI USRP-2901 software-defined radio jammer. Extensive experiments validate the effectiveness of the proposed framework under both normal and intentional wireless jamming conditions.

\end{enumerate}

The remainder of this paper is organized as follows. Section II reviews the related literature on autonomous vehicle platooning, LoRa-based V2V communication, and anti-jamming techniques. Section III presents the system model. Section IV describes the experimental setup and implementation details. Section V presents the experimental results and performance evaluation. Section VI discusses the whole paper works. Finally, Section VII concludes the paper and outlines future research directions.

\section{Related Work}

Autonomous vehicle platooning has attracted considerable attention from both academia and industry due to its ability to improve traffic efficiency, enhance road safety, reduce fuel consumption, and increase roadway capacity\cite{tsugawa2013overview}. Recent advances in autonomous driving, wireless communication, and artificial intelligence have significantly accelerated research in cooperative driving systems. Nevertheless, practical platoon deployment continues to face numerous challenges, including communication reliability, dynamic topology management, cybersecurity, and real-time autonomous coordination. This section reviews the most relevant literature and identifies the research gaps addressed by this work.





\subsection{Autonomous Vehicle Platooning}

Autonomous vehicle platooning enables multiple vehicles to travel cooperatively by maintaining predefined inter-vehicle distances through continuous sensing and wireless communication. Existing platooning systems typically employ Adaptive Cruise Control (ACC), Cooperative Adaptive Cruise Control (CACC), computer vision, LiDAR, radar, and Global Navigation Satellite Systems (GNSS) to maintain longitudinal and lateral vehicle stability \cite{Braiteh2024,Shladover2012,Ploeg2014}. 

Recent studies have demonstrated the effectiveness of deep learning and computer vision techniques for lane detection, obstacle recognition, and autonomous steering in platooning applications \cite{Badue2021,Gupta2021}. Similarly, LiDAR-based perception has become increasingly popular because of its robustness under varying illumination conditions and its ability to accurately estimate inter-vehicle distance and relative heading \cite{Liu2023}. Several commercial autonomous driving platforms also combine multiple sensing modalities to improve perception reliability. 

Despite these advances, most existing platooning studies assume that communication between vehicles remains continuously available and that platoon membership remains fixed throughout the driving process. Consequently, communication failures and dynamic topology changes are often neglected during autonomous control design \cite{Braiteh2024,Zheng2024}. 





\subsection{Dynamic Platoon Formation and Management}

Dynamic platooning has emerged as an important research topic because practical transportation systems require vehicles to autonomously join or leave an existing platoon according to their routes, destinations, or surrounding traffic conditions. Various centralized and distributed platoon management strategies have been proposed to coordinate vehicle insertion, departure, merging, and splitting while preserving platoon stability and communication connectivity \cite{Fernandes2012,Braiteh2024}.

Centralized approaches generally rely on roadside infrastructure, cloud servers, or dedicated platoon coordinators to organize vehicle membership and platoon scheduling. Although these methods provide global coordination and optimization, they introduce additional communication overhead, increase decision latency, and create potential single points of failure. In contrast, distributed approaches allow vehicles to negotiate platoon membership directly through V2V communication, thereby improving scalability and reducing infrastructure dependence. However, many existing distributed approaches assume reliable wireless communication and rarely consider communication failures or malicious interference during the joining and leaving processes \cite{Li2021,Zheng2024}.

Furthermore, relatively few studies integrate dynamic platoon management with autonomous perception and onboard decision-making systems. Most existing works evaluate platoon management or communication protocols independently of autonomous driving functions such as lane following, vehicle tracking, and obstacle perception, thereby limiting their applicability in practical autonomous platooning environments \cite{Braiteh2024,Liu2023}.

\subsection{LoRa-Based Vehicle-to-Vehicle Communication}

LoRa has recently attracted considerable interest as a low-power, long-range wireless communication technology for Internet of Things (IoT), smart transportation, and connected vehicle applications. Compared with conventional wireless technologies such as Wi-Fi, Bluetooth, and ZigBee, LoRa provides significantly longer communication range, low power consumption, and low deployment cost, making it well suited for lightweight embedded autonomous vehicle platforms \cite{Centenaro2016,Adelantado2017}.

Several researchers have investigated the use of LoRa for cooperative driving, intelligent transportation systems, and vehicular communication. Experimental studies have demonstrated that LoRa can reliably transmit low-bandwidth control messages over long communication distances while maintaining modest energy consumption and acceptable communication latency \cite{Marini2020,Farooq2022}. These characteristics make LoRa particularly suitable for exchanging platoon control commands, vehicle status information, and emergency notifications in autonomous vehicle platooning.

Software-defined radio (SDR) implementations have also demonstrated the feasibility of generating and receiving LoRa waveforms using platforms such as the NI USRP family together with GNU Radio \cite{Knight2016,Tapparel2020}. Although SDR-based implementations provide exceptional flexibility for physical-layer experimentation and protocol development, they typically require external computing platforms, resulting in higher hardware complexity, computational requirements, and power consumption. Consequently, dedicated embedded LoRa transceiver modules remain more suitable for compact autonomous robotic vehicles operating under real-time constraints.

Although previous studies have demonstrated the feasibility of LoRa communication for intelligent transportation applications, relatively few integrate LoRa communication with autonomous vehicle perception, dynamic platoon management, intelligent wireless jammer detection, and adaptive communication recovery within a unified real-time autonomous platooning framework.

\subsection{Machine Learning-Based Jammer Detection}

Machine learning has recently emerged as an effective approach for wireless jammer detection because of its ability to learn complex relationships among multiple communication features and distinguish malicious interference from normal channel variations. Supervised learning algorithms, including Random Forest (RF), Support Vector Machine (SVM), K-Nearest Neighbors (KNN), Gradient Boosting (GB), Artificial Neural Networks (ANNs), and deep learning models, have demonstrated promising performance for wireless interference classification and communication anomaly detection \cite{Han2022,Alsaedi2023,Shafin2020}.

Unlike conventional threshold-based approaches that rely on individual communication metrics, machine learning methods jointly analyze multiple communication features, including the received signal strength indicator (RSSI), signal-to-noise ratio (SNR), packet delivery ratio (PDR), acknowledgment (ACK) status, round-trip time (RTT), packet loss, and their temporal characteristics to identify abnormal communication behavior. The joint analysis of heterogeneous communication features generally provides improved detection accuracy and robustness under dynamic wireless environments \cite{Alsaedi2023,Zhang2023}.

Despite these advances, most existing machine learning studies focus primarily on communication classification and wireless intrusion detection without considering their integration into autonomous vehicle platooning systems. Consequently, the interaction between intelligent jammer detection, autonomous vehicle perception, dynamic platoon management, and adaptive communication recovery remains insufficiently explored. These limitations motivate the development of the proposed JATNet, which integrates intelligent wireless jammer detection with adaptive frequency hopping and autonomous platoon coordination within a unified cyber-physical framework.

\subsection{Anti-Jamming Techniques for Vehicular Networks}

Wireless jamming remains one of the most significant cybersecurity threats in cooperative vehicular communication because malicious interference can delay or prevent the delivery of safety-critical messages, thereby degrading vehicle coordination and compromising driving safety. Existing anti-jamming techniques include spread-spectrum communication, adaptive frequency hopping, transmission power control, channel coding, directional antennas, cooperative relaying, and spectrum sensing to improve communication resilience under hostile wireless environments \cite{Pelechrinis2011,Han2022}.

Among these approaches, adaptive frequency hopping has received considerable attention because it enables communication systems to migrate to less congested frequency channels once persistent interference has been detected. However, determining the appropriate hopping instant remains a challenging problem. Conventional threshold-based approaches generally rely on individual communication metrics such as the received signal strength indicator (RSSI) or signal-to-noise ratio (SNR). Since these measurements naturally fluctuate because of fading, mobility, multipath propagation, and environmental interference, threshold-based methods may generate false alarms or unnecessary channel switching, thereby reducing communication efficiency \cite{Zhang2023}.

Consequently, intelligent jammer detection mechanisms capable of distinguishing intentional wireless attacks from normal channel variations are essential for effective adaptive frequency hopping. Recent studies have shown that machine learning and deep learning techniques can exploit multiple communication features simultaneously, providing more accurate and robust jammer detection than conventional threshold-based methods under dynamic wireless environments \cite{Han2022,Alsaedi2023}. Nevertheless, relatively few existing studies integrate intelligent jammer detection with autonomous vehicle perception, dynamic platoon management, and adaptive communication recovery within a unified autonomous vehicle platooning framework.

\subsection{Research Gap Summary}

Although significant progress has been achieved in autonomous vehicle platooning, wireless communication, dynamic platoon management, and machine learning-based jammer detection, existing studies typically investigate these components independently. To the best of the authors' knowledge, limited work has simultaneously integrates autonomous lane following, LiDAR-based vehicle tracking, reliable LoRa communication, dynamic vehicle joining and leaving, machine learning-based jammer detection, adaptive frequency hopping, and embedded real-time implementation within a single autonomous platooning framework.

The proposed framework addresses these limitations by providing an integrated AI-enabled autonomous platooning system that combines autonomous perception, reliable embedded communication, dynamic platoon management, intelligent jammer detection, and adaptive frequency hopping while maintaining continuous autonomous vehicle coordination under both normal and adverse wireless communication conditions.

\begin{table*}[!t]
\centering
\caption{Comparison of Representative Autonomous Platooning and
Vehicular Communication Security Frameworks}
\label{tab:related_comparison}

\renewcommand{\arraystretch}{1.18}
\setlength{\tabcolsep}{2.5pt}
\footnotesize

\begin{tabular}{
p{1.2cm}   
p{0.65cm}   
p{0.70cm}   
p{0.70cm}   
p{0.70cm}   
p{0.75cm}   
p{0.75cm}   
p{0.65cm}   
p{11.00cm}   
}

\hline

\centering\textbf{Ref.} &

\centering
\rotatebox{90}{
\makecell[c]{\textbf{Lane}\\\textbf{Following}}
} &

\centering
\rotatebox{90}{
\makecell[c]{\textbf{Predecessor}\\\textbf{Tracking}}
} &

\centering
\rotatebox{90}{
\makecell[c]{\textbf{Wireless V2V}\\\textbf{Comm.}}
} &

\centering
\rotatebox{90}{
\makecell[c]{\textbf{Dynamic}\\\textbf{Formation}}
} &

\centering
\rotatebox{90}{
\makecell[c]{\textbf{ML-Based}\\\textbf{Jammer Det.}}
} &

\centering
\rotatebox{90}{
\makecell[c]{\textbf{Adaptive}\\\textbf{Channel Switch}}
} &

\centering
\rotatebox{90}{
\makecell[c]{\textbf{Real}\\\textbf{Testbed}}
} &

\centering
\rotatebox{90}{
\makecell[c]{\textbf{Primary}\\
\textbf{Contribution}\\
\textbf{Limitation}}
}
\tabularnewline
\hline

\cite{Shladover2012} &
-- &
-- &
\checkmark &
-- &
-- &
-- &
\checkmark &
Cooperative Adaptive Cruise Control for vehicle platooning and traffic-flow
improvement; communication security and dynamic platoon reconfiguration
are not addressed. \\

\cite{Ploeg2014} &
-- &
\checkmark &
\checkmark &
-- &
-- &
-- &
\checkmark &
String-stable cooperative vehicle platooning with inter-vehicle
communication; jammer detection and adaptive channel recovery are not
considered. \\

\cite{Fernandes2012} &
-- &
\checkmark &
\checkmark &
$\circ$ &
-- &
-- &
\checkmark &
Autonomous platooning with inter-vehicle communication and mitigation of
communication delay; intelligent wireless attack detection is not included. \\

\cite{Li2021} &
-- &
\checkmark &
\checkmark &
\checkmark &
-- &
-- &
-- &
Distributed platoon control under dynamic topology; assumes reliable
communication and does not consider wireless jamming attacks. \\

\cite{Zheng2024} &
-- &
\checkmark &
\checkmark &
$\circ$ &
-- &
-- &
-- &
Platoon stability and robustness under communication disruption;
intelligent jammer classification and adaptive frequency hopping are not
integrated. \\

\cite{Marini2020} &
-- &
-- &
\checkmark &
-- &
-- &
-- &
\checkmark &
Experimental evaluation of LoRa communication for intelligent
transportation applications; autonomous platoon control and security are
not addressed. \\

\cite{Farooq2022} &
-- &
-- &
\checkmark &
-- &
-- &
-- &
$\circ$ &
LoRa-based vehicular communication with emphasis on connectivity and
communication performance; dynamic autonomous platooning is not integrated. \\

\cite{Knight2016} &
-- &
-- &
\checkmark &
-- &
-- &
-- &
\checkmark &
Software-defined-radio implementation of the LoRa physical layer;
focuses on communication rather than autonomous platooning or security. \\

\cite{Zhang2023} &
-- &
-- &
\checkmark &
-- &
\checkmark &
\checkmark &
-- &
Machine-learning-assisted anti-jamming communication with adaptive
frequency hopping; no physical autonomous platooning implementation. \\

\cite{Pelechrinis2011} &
-- &
-- &
\checkmark &
-- &
$\circ$ &
$\circ$ &
-- &
Comprehensive analysis of wireless jamming attacks and countermeasures;
does not address autonomous vehicle platooning. \\

\cite{Shafin2020} &
-- &
-- &
\checkmark &
-- &
\checkmark &
-- &
-- &
AI-enabled wireless communication and anomaly-detection concepts;
not developed specifically for autonomous platoon operation. \\

\hline

\textbf{Proposed} &
\checkmark &
\checkmark &
\checkmark &
\checkmark &
\checkmark &
\checkmark &
\checkmark &
\textbf{Unified AI-enabled autonomous platooning framework integrating
vision-based leader navigation, LiDAR-based predecessor tracking,
LoRa V2V communication, dynamic join/leave operation, JATNet-based
jammer detection, and adaptive frequency hopping.} \\

\hline
\multicolumn{9}{l}{
\scriptsize
$\checkmark$: explicitly implemented/evaluated;
$\circ$: partially addressed;
--: not reported.
} \\
\end{tabular}
\end{table*}

\section{System Model and Problem Formulation}
\label{sec:system_model}

\subsection{Overall Platoon System Model}
\label{subsec:overall_system_model}

\begin{figure*}[!t]
    \centering
    \includegraphics[
        width=\textwidth
    ]{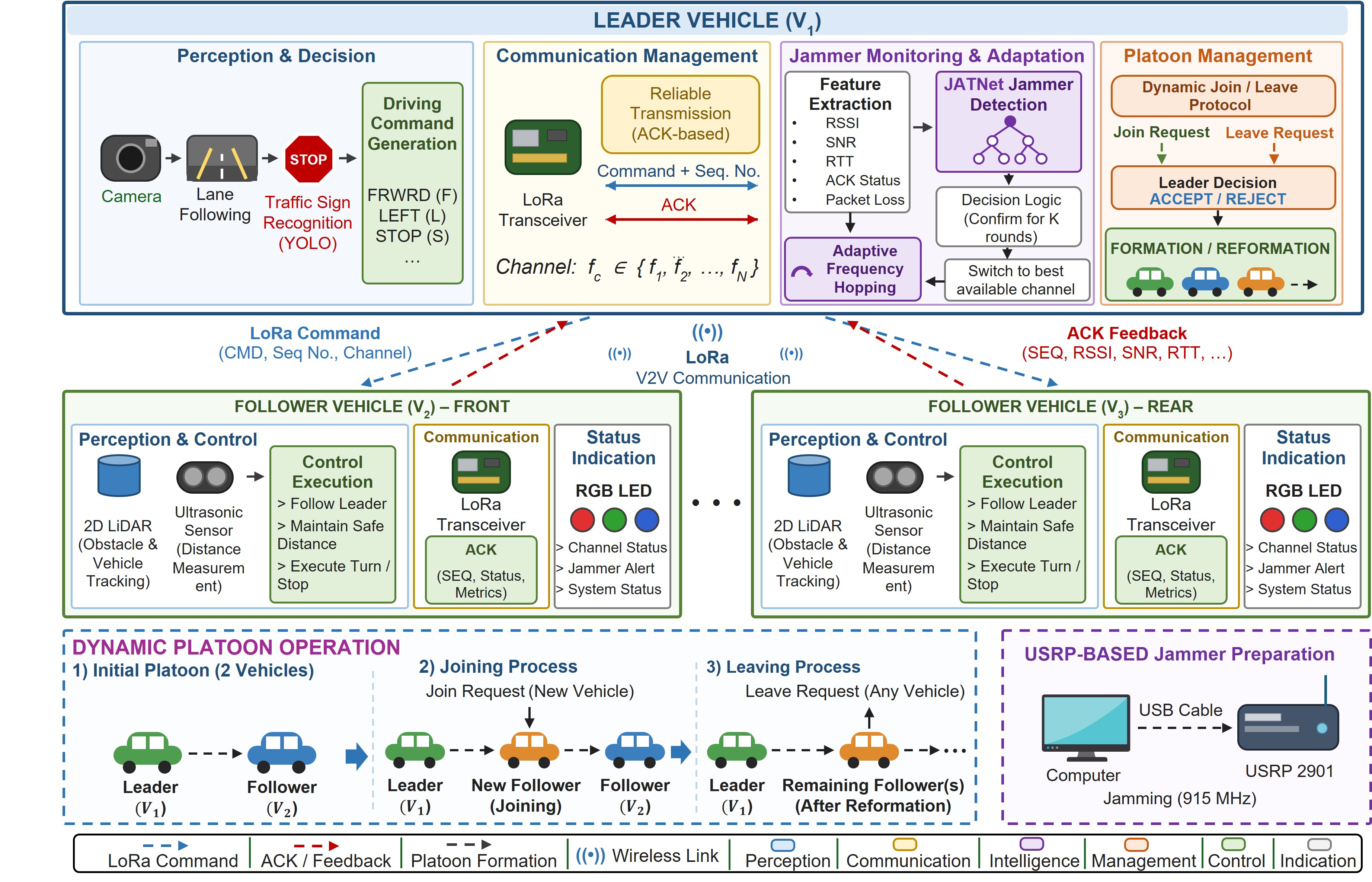}
    \caption{Overall architecture of the proposed AI-enabled dynamic
    autonomous vehicle platooning framework. The leader vehicle performs
    vision-based lane following, machine-learning-based traffic-sign
    recognition, reliable LoRa communication, dynamic platoon management,
    JATNet-based wireless jammer detection, and adaptive frequency
    hopping. The follower vehicles perform LiDAR-based preceding-vehicle
    tracking, inter-vehicle distance regulation, ultrasonic safety
    monitoring, received-command execution, and acknowledgment
    transmission. A separate USRP-2901 configured through GNU Radio
    generates controlled Gaussian-noise interference for evaluating the
    anti-jamming capability of the proposed framework.}
    \label{fig:overall_architecture}
\end{figure*}

The proposed framework considers an autonomous vehicle platoon operating
as a distributed cyber-physical system consisting of one leader vehicle
and multiple follower vehicles that cooperate through wireless
V2V communication while simultaneously performing
autonomous perception and motion control. Unlike conventional platooning
systems that assume a fixed vehicle configuration, the proposed framework
supports dynamic platoon reconfiguration, allowing autonomous vehicles to
join or leave the platoon during normal operation without interrupting
cooperative driving. The overall architecture of the proposed system is
illustrated in Fig.~\ref{fig:overall_architecture}.

Let the platoon at discrete time instant $k$ be represented by

\begin{equation}
\mathcal{P}(k)
=
\left(
\mathcal{V}(k),
\mathcal{E}(k)
\right),
\label{eq:platoon_graph}
\end{equation}
where $\mathcal{V}(k)$ denotes the set of active vehicles and
$\mathcal{E}(k)$ represents the set of communication or coordination
relationships among the active vehicles.

The active vehicle set is defined as

\begin{equation}
\mathcal{V}(k)
=
\left\{
V_L,
V_{F_1},
V_{F_2},
\ldots,
V_{F_{N_f}}
\right\},
\label{eq:active_vehicle_set}
\end{equation}
where $V_L$ denotes the leader vehicle, $V_{F_i}$ represents the
$i$th follower vehicle, and $N_f$ is the number of currently active
followers.

In the implemented platoon, the initial configuration contains the
leader vehicle and the permanent rear follower,

\begin{equation}
\mathcal{V}(0)
=
\left\{
V_L,
V_{F_2}
\right\}.
\label{eq:initial_vehicle_set}
\end{equation}

Follower vehicle $V_{F_1}$ is initially outside the active platoon.
After its join request is accepted, the active vehicle set becomes

\begin{equation}
\mathcal{V}(k^{+})
=
\left\{
V_L,
V_{F_1},
V_{F_2}
\right\},
\label{eq:joined_vehicle_set}
\end{equation}
where $k^{+}$ denotes the system state immediately after completion of
the joining and formation procedure.

When $V_{F_1}$ leaves the platoon, the active vehicle set is updated as

\begin{equation}
\mathcal{V}(k^{+})
=
\mathcal{V}(k)
\setminus
\left\{
V_{F_1}
\right\}
=
\left\{
V_L,
V_{F_2}
\right\},
\label{eq:leave_vehicle_set}
\end{equation}
and the remaining vehicles automatically restore the original
two-vehicle formation.

Each vehicle is represented as an autonomous cyber-physical node,

\begin{equation}
V_i
=
\left(
\mathcal{S}_i,
\mathcal{P}_i,
\mathcal{C}_i,
\mathcal{A}_i
\right),
\label{eq:vehicle_functional_model}
\end{equation}
where $\mathcal{S}_i$ denotes the onboard sensing subsystem, $\mathcal{P}_i$ denotes the perception and processing subsystem, $\mathcal{C}_i$ denotes the wireless communication subsystem, and $\mathcal{A}_i$ denotes the actuation and motion-control subsystem.


For the leader vehicle, the primary sensing set is

\begin{equation}
\mathcal{S}_L
=
\left\{
\text{monocular camera, ultrasonic sensor}
\right\},
\label{eq:leader_sensor_set}
\end{equation}
which supports vision-based lane detection and machine-learning-based
traffic-sign recognition, and ultrasonic detects the object on the left or right side of the leader.

For follower vehicle $V_{F_i}$, the sensing set is

\begin{equation}
\mathcal{S}_{F_i}
=
\left\{
\text{2-D LiDAR},
\text{ultrasonic sensor}
\right\}.
\label{eq:follower_sensor_set}
\end{equation}

The LiDAR sensor estimates the relative distance and bearing of the
preceding vehicle, whereas the ultrasonic sensor provides an independent
short-range collision-prevention mechanism.

The operational responsibilities of the leader are represented as

\begin{equation}
\mathcal{T}_L
=
\left\{
\mathcal{T}_{\mathrm{lane}},
\mathcal{T}_{\mathrm{sign}},
\mathcal{T}_{\mathrm{comm}},
\mathcal{T}_{\mathrm{jam}},
\mathcal{T}_{\mathrm{manage}}
\right\},
\label{eq:leader_tasks}
\end{equation}
where $\mathcal{T}_{\mathrm{lane}}$ denotes vision-based lane detection and steering control, $\mathcal{T}_{\mathrm{sign}}$ denotes ML-based traffic-sign detection, $\mathcal{T}_{\mathrm{comm}}$ denotes reliable LoRa command transmission and ACK processing, $\mathcal{T}_{\mathrm{jam}}$ denotes ML-based jammer detection and adaptive frequency hopping, and $\mathcal{T}_{\mathrm{manage}}$ denotes dynamic join, leave, formation, and reformation management.


Similarly, the operational responsibilities of follower $V_{F_i}$ are

\begin{equation}
\mathcal{T}_{F_i}
=
\left\{
\mathcal{T}_{\mathrm{track}},
\mathcal{T}_{\mathrm{distance}},
\mathcal{T}_{\mathrm{execute}},
\mathcal{T}_{\mathrm{ack}},
\mathcal{T}_{\mathrm{safety}}
\right\},
\label{eq:follower_tasks}
\end{equation}
where $\mathcal{T}_{\mathrm{track}}$ denotes LiDAR-based tracking of the preceding vehicle, $\mathcal{T}_{\mathrm{distance}}$ denotes longitudinal spacing regulation, $\mathcal{T}_{\mathrm{execute}}$ denotes execution of received platoon commands, $\mathcal{T}_{\mathrm{ack}}$ denotes acknowledgment transmission, and $\mathcal{T}_{\mathrm{safety}}$ denotes ultrasonic emergency stopping.


The complete state of vehicle $V_i$ is expressed as

\begin{equation}
\mathbf{x}_i(k)
=
\begin{bmatrix}
\mathbf{x}^{\mathrm{mot}}_i(k)\\
\mathbf{x}^{\mathrm{per}}_i(k)\\
\mathbf{x}^{\mathrm{com}}_i(k)\\
\mathbf{x}^{\mathrm{mem}}_i(k)
\end{bmatrix},
\label{eq:complete_vehicle_state}
\end{equation}
where $\mathbf{x}^{\mathrm{mot}}_i(k)$ is the motion state,
$\mathbf{x}^{\mathrm{per}}_i(k)$ is the perception state,
$\mathbf{x}^{\mathrm{com}}_i(k)$ is the communication state, and
$\mathbf{x}^{\mathrm{mem}}_i(k)$ is the platoon-membership state.

The complete platoon state is therefore represented as

\begin{equation}
\mathbf{X}(k)
=
\begin{bmatrix}
\mathbf{x}_L^{T}(k) &
\mathbf{x}_{F_1}^{T}(k) &
\mathbf{x}_{F_2}^{T}(k) &
\cdots &
\mathbf{x}_{F_{N_f}}^{T}(k)
\end{bmatrix}^{T}.
\label{eq:complete_platoon_state}
\end{equation}

The closed-loop information flow of the proposed platoon can be
summarized as


\begin{equation}
\mathcal{I}_{S}
\rightarrow
\mathcal{I}_{P}
\rightarrow
\mathcal{I}_{D}
\rightarrow
\mathcal{I}_{C}
\rightarrow
\mathcal{I}_{A},
\label{eq:closed_loop_information_flow}
\end{equation}
where
$\mathcal{I}_{S}$,
$\mathcal{I}_{P}$,
$\mathcal{I}_{D}$,
$\mathcal{I}_{C}$,
and
$\mathcal{I}_{A}$
denote the sensor, perception, decision, communication, and actuation information, respectively.The sensor measurements are processed to obtain perception results,
the leader generates navigation and platoon-management decisions, the
decisions are transmitted to the active followers, and each vehicle
executes the corresponding motion-control action.

Accordingly, the proposed autonomous platooning framework simultaneously
integrates two artificial intelligence functions. The first is a
YOLO-based traffic-sign detector\cite{sohan2024review} employed by the leader vehicle for
navigation decision making. The second is the proposed Jammer-Aware
Two-stream Network (JATNet), which performs intelligent wireless jammer
detection by jointly learning radio-quality and communication-reliability
features for communication-security monitoring. Vision-based lane
detection is implemented as a classical computer-vision and control
function and is therefore not treated as a machine-learning model in
this work.

This integrated architecture provides the foundation for the vehicle
kinematics model, leader perception framework, follower tracking
controller, reliable LoRa communication protocol, dynamic platoon
formation and reformation mechanism, and the JATNet-based adaptive
frequency-hopping strategy presented in the following subsections.



\subsection{Vehicle Kinematics and Platoon Geometry}
\label{subsec:vehicle_model}

\begin{figure}[!t]
\centering
\includegraphics[width=0.95\columnwidth]{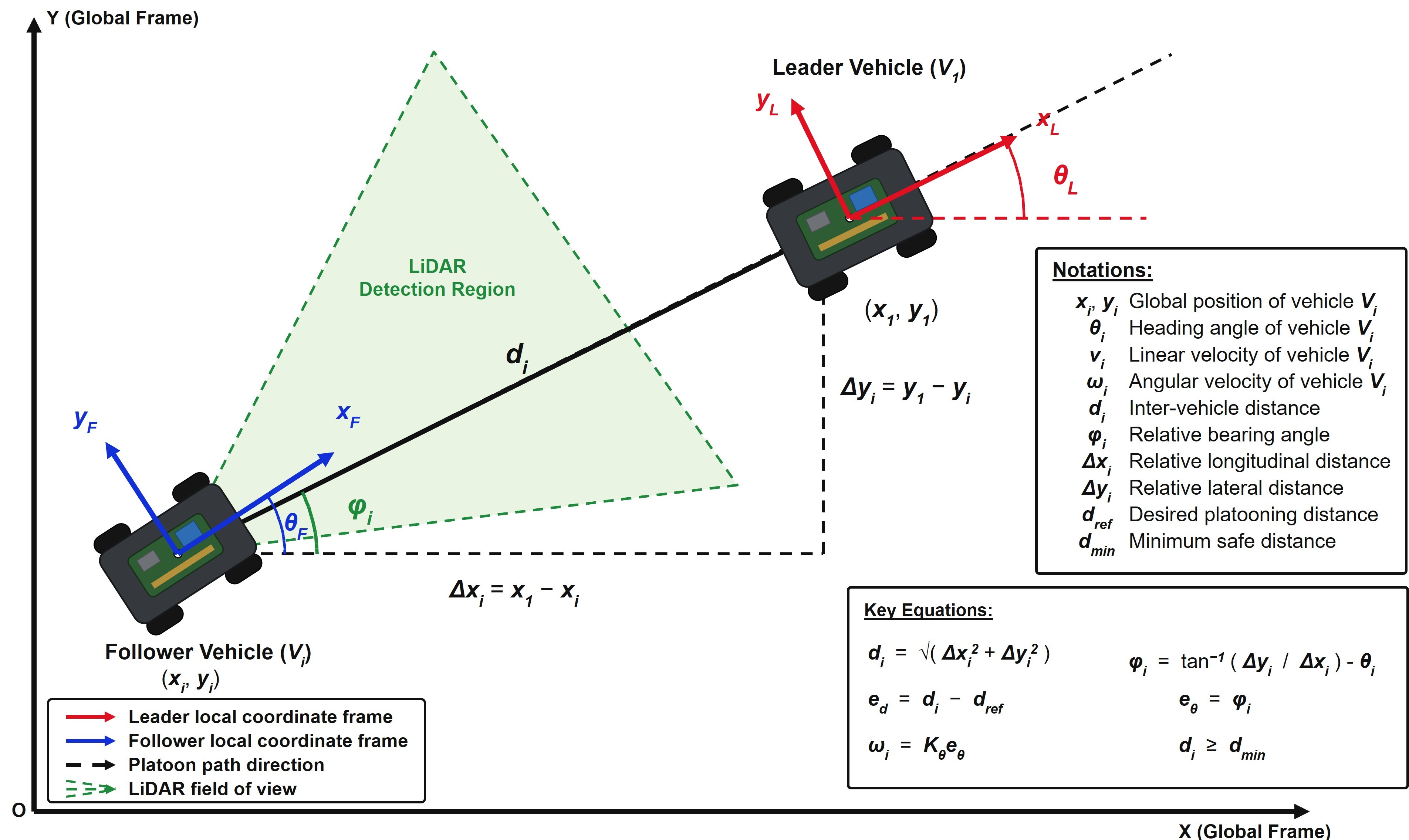}
\caption{Global and local coordinate systems of the leader and follower vehicles with inter-vehicle distance
and relative bearing angle measured using LiDAR for autonomous platoon tracking.
}
\label{fig:vehicle_model}
\end{figure}

This subsection establishes the mathematical motion model of the robotic
vehicles and defines the geometric relationships used throughout the
proposed autonomous platooning framework. The derived equations describe
the motion of both the leader and follower vehicles and provide the
foundation for lane following, LiDAR-based vehicle tracking,
inter-vehicle distance regulation, and platoon stability analysis. The vehicle coordinate system is illustrated in Fig.~\ref{fig:vehicle_model}.

\subsubsection{Vehicle Coordinate System}

A global Cartesian coordinate system is considered, where each vehicle is
represented by its planar position and heading angle. The state vector of
vehicle $i$ at time instant $k$ is

\begin{equation}
\mathbf{x}_i(k)=
\begin{bmatrix}
x_i(k)\\
y_i(k)\\
\theta_i(k)
\end{bmatrix},
\label{eq:state_vector}
\end{equation}
where $x_i(k)$ and $y_i(k)$ denote the vehicle position, while
$\theta_i(k)$ represents its heading angle.

\subsubsection{Differential-Drive Vehicle Model}

Since each robotic vehicle employs independent left and right drive
motors, the vehicle motion is modeled using the standard
differential-drive kinematic model.

The continuous-time equations are

\begin{equation}
\dot{x}_i=v_i\cos\theta_i,
\label{eq:xdot}
\end{equation}

\begin{equation}
\dot{y}_i=v_i\sin\theta_i,
\label{eq:ydot}
\end{equation}

\begin{equation}
\dot{\theta}_i=\omega_i,
\label{eq:thetadot}
\end{equation}
where $v_i$ denotes the linear velocity and $\omega_i$ denotes the
angular velocity. Dot means Rate of change.

Considering a sampling interval $T_s$, the discrete-time model becomes

\begin{equation}
x_i(k+1)
=
x_i(k)
+
T_sv_i(k)\cos\theta_i(k),
\label{eq:x_discrete}
\end{equation}

\begin{equation}
y_i(k+1)
=
y_i(k)
+
T_sv_i(k)\sin\theta_i(k),
\label{eq:y_discrete}
\end{equation}

\begin{equation}
\theta_i(k+1)
=
\theta_i(k)
+
T_s\omega_i(k).
\label{eq:theta_discrete}
\end{equation}

\subsubsection{Relative Platoon Geometry}

Each follower estimates the relative position of its preceding vehicle.

The longitudinal and lateral relative displacements are

\begin{equation}
\Delta x_i
=
x_{1}-x_i,
\label{eq:dx}
\end{equation}

\begin{equation}
\Delta y_i
=
y_{1}-y_i.
\label{eq:dy}
\end{equation}

The relative inter-vehicle distance is computed as

\begin{equation}
d_i
=
\sqrt{
(\Delta x_i)^2
+
(\Delta y_i)^2
},
\label{eq:distance}
\end{equation}
while the relative bearing angle is

\begin{equation}
\phi_i
=
\tan^{-1}
\left(
\frac{\Delta y_i}
{\Delta x_i}
\right)
-
\theta_i.
\label{eq:bearing}
\end{equation}

These two variables are directly estimated from the LiDAR measurements
and constitute the primary feedback signals for follower steering and
distance regulation.

\subsubsection{Inter-Vehicle Distance Regulation}

Let $d_{\mathrm{ref}}$ denote the desired platoon spacing. The distance regulation error is therefore defined as

\begin{equation}
e_{d,i}
=
d_i-d_{\mathrm{ref}}.
\label{eq:distance_error}
\end{equation}

A positive error indicates that the follower is farther than the desired
spacing, whereas a negative value indicates that the follower is too
close to its preceding vehicle.

\subsubsection{Heading Regulation}

The heading error is expressed as

\begin{equation}
e_{\theta,i}
=
\phi_i,
\label{eq:heading_error}
\end{equation}
and the angular steering command is generated according to

\begin{equation}
\omega_i
=
K_{\theta}
e_{\theta,i},
\label{eq:omega}
\end{equation}
where $K_{\theta}>0$ denotes the steering gain.

\subsubsection{Longitudinal Velocity Model}

Instead of maintaining a constant velocity, the follower speed is
adaptively adjusted according to the measured LiDAR distance,

\begin{equation}
v_i=f(d_i),
\label{eq:velocity_function}
\end{equation}
which is implemented as

\begin{equation}
v_i=
\begin{cases}
0,
&
d_i\le d_{\min},
\\[2mm]
v_{\mathrm{slow}},
&
d_{\min}<d_i<d_{\mathrm{ref}},
\\[2mm]
v_{\mathrm{track}},
&
d_{\mathrm{ref}}\le d_i<d_{\mathrm{far}},
\\[2mm]
v_{\mathrm{fast}},
&
d_i\ge d_{\mathrm{far}}.
\end{cases}
\label{eq:piecewise_velocity}
\end{equation}

This piecewise model closely matches the actual controller implemented
on the robotic follower vehicles.

\subsubsection{Differential Steering Model} \label{subsubsecDSM}

Let $v_b$ denote the nominal forward velocity. The steering correction is

\begin{equation}
\Delta v_i
=
K_s
e_{\theta,i},
\label{eq:steering}
\end{equation}
where $K_s$ denotes the steering gain.

The left and right wheel velocities are therefore

\begin{equation}
v_{L,i}
=
v_b
-
\Delta v_i,
\label{eq:left_motor}
\end{equation}

\begin{equation}
v_{R,i}
=
v_b
+
\Delta v_i.
\label{eq:right_motor}
\end{equation}

These equations represent the differential steering mechanism employed
by the follower vehicles to align themselves with the trajectory of the
preceding vehicle.

\subsubsection{Safety Constraint} \label{subsubSC}

In addition to the LiDAR-based longitudinal distance regulation in equation
\eqref{eq:piecewise_velocity}, an independent ultrasonic safety layer is
employed to prevent inter-vehicle collisions. Let
$d_{\mathrm{sonar}}$ denote the distance measured by the ultrasonic
sensor. The safe operating condition is

\begin{equation}
d_{\mathrm{sonar}} \ge d_{\min},
\label{eq:safety_constraint}
\end{equation}
where $d_{\min}$ denotes the minimum safe distance. Whenever

\begin{equation}
d_{\mathrm{sonar}} < d_{\min},
\label{eq:emergency_stop}
\end{equation}
the ultrasonic safety layer overrides the normal LiDAR-based
longitudinal controller and immediately commands the follower to enter
the emergency-stop state.








\subsubsection{Platoon Stability Objective}

The desired platoon behavior is achieved when both the longitudinal
distance error and the heading error converge to zero,

\begin{equation}
\lim_{k\rightarrow\infty}
e_{d,i}(k)
=
0,
\label{eq:distance_convergence}
\end{equation}

\begin{equation}
\lim_{k\rightarrow\infty}
e_{\theta,i}(k)
=
0.
\label{eq:heading_convergence}
\end{equation}

Under these conditions, each follower converges toward the trajectory of
its preceding vehicle while maintaining the desired inter-vehicle
spacing, thereby ensuring stable platoon motion.

\subsection{Leader Perception and Decision-Making}
\label{subsec:leader_perception}

\begin{figure}[!t]
\centering
\includegraphics[width=0.95\columnwidth]{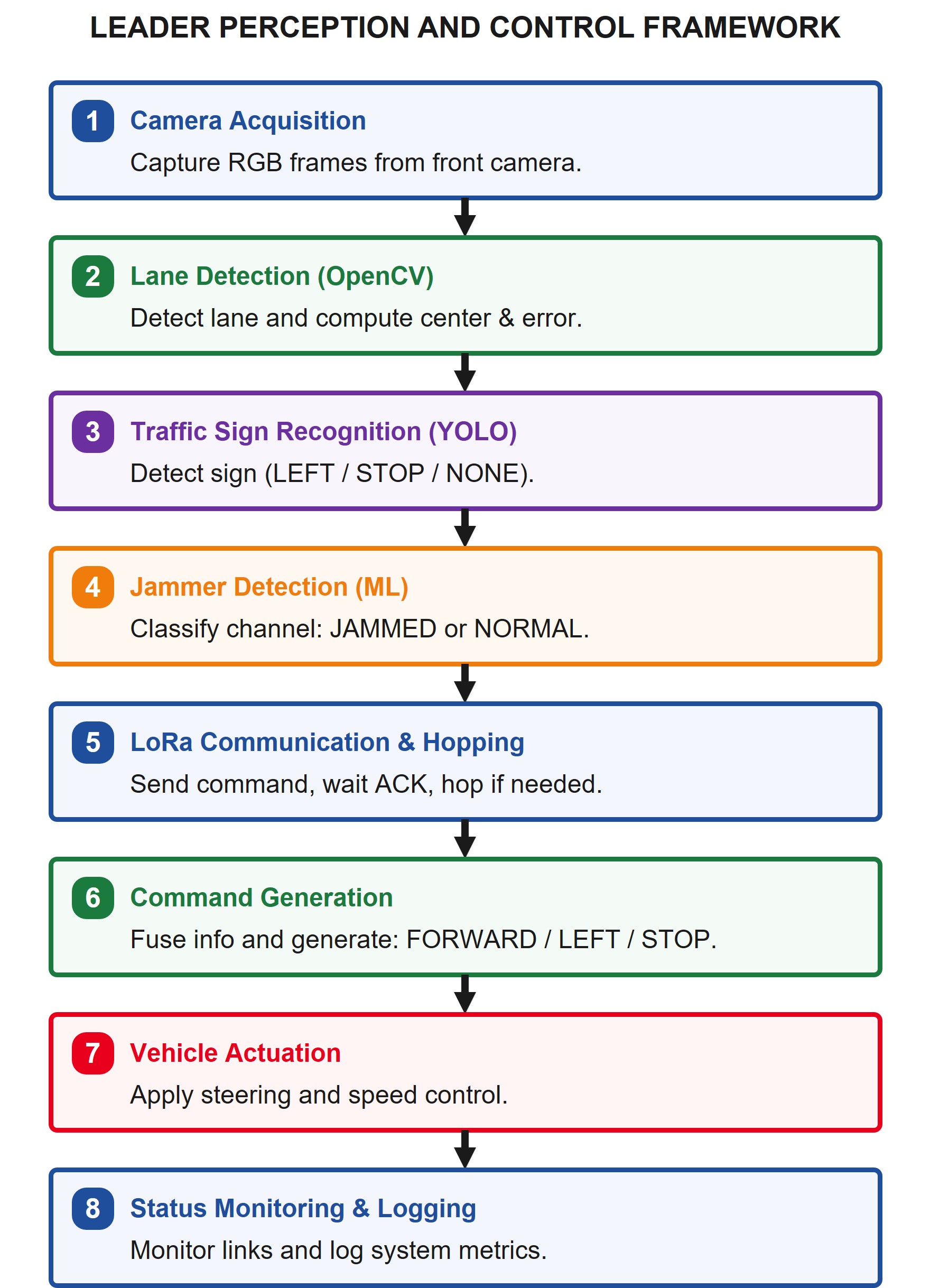}
\caption{Leader perception and decision-making pipeline. Camera images are processed simultaneously by the vision-based lane detection module and the YOLO-based traffic-sign detector. The outputs are fused by the decision logic to generate the vehicle motion command, which is executed locally by the leader and subsequently transmitted to all active follower vehicles through the LoRa communication subsystem.}
\label{fig:leader_perception}
\end{figure}

The leader vehicle is responsible for autonomous navigation and serves as
the decision-making node of the proposed platooning framework. Unlike
the follower vehicles, which rely on LiDAR measurements to track their
preceding vehicle, the leader continuously observes the surrounding road
environment using an onboard monocular camera. The acquired image
sequence is processed through two complementary perception modules,
namely a vision-based lane detection algorithm and a
machine-learning-based traffic-sign detection model. The outputs of
these two perception modules are subsequently fused to generate the
driving command transmitted to all active follower vehicles. The overall
leader perception pipeline is illustrated in
Fig.~\ref{fig:leader_perception}.

\subsubsection{Camera Image Acquisition}

The leader vehicle continuously captures forward-looking road images
using a Raspberry Pi camera module. Each captured frame is resized to a
fixed resolution before undergoing image preprocessing to reduce
computational complexity and maintain a stable real-time processing
frequency. Since autonomous navigation requires continuous perception,
camera frames are processed sequentially throughout vehicle operation.

Let the captured image at time instant $k$ be represented as

\begin{equation}
I(k)\in\mathbb{R}^{H\times W\times3},
\label{eq:image}
\end{equation}
where $H$ and $W$ denote the image height and width, respectively.

The acquired frame is subsequently forwarded to both the lane detection
and traffic-sign detection modules for parallel processing.

\subsubsection{Vision-Based Lane Detection}

The first perception module estimates the driving lane using a
vision-based image-processing algorithm. Unlike deep-learning-based lane
segmentation methods, the proposed implementation employs a lightweight
computer-vision pipeline suitable for embedded robotic platforms.

After image preprocessing, a region of interest (ROI) corresponding to
the lower portion of the road image is extracted in order to suppress
irrelevant background information. The lane center is then estimated
from the detected lane boundaries.

Let

\begin{equation}
x_{\mathrm{lane}}(k)
\end{equation}
denote the estimated lane center, while

\begin{equation}
x_{\mathrm{center}}
\end{equation}
represents the image center.

The lateral lane error is therefore

\begin{equation}
e_{\mathrm{lane}}(k)
=
x_{\mathrm{lane}}(k)
-
x_{\mathrm{center}}.
\label{eq:lane_error}
\end{equation}

The steering decision is generated according to

\begin{equation}
u_{\mathrm{lane}}(k)
=
\begin{cases}
\mathrm{LEFT}, &
e_{\mathrm{lane}}<-\delta,
\\
\mathrm{RIGHT}, &
e_{\mathrm{lane}}>\delta,
\\
\mathrm{FORWARD}, &
|e_{\mathrm{lane}}|\le\delta,
\end{cases}
\label{eq:lane_control}
\end{equation}
where $\delta$ denotes the allowable lane-centering threshold.

Whenever lane markings cannot be reliably detected, the leader
temporarily maintains its previous steering direction while continuing
to acquire new camera frames until valid lane information becomes
available.

\subsubsection{Machine-Learning-Based Traffic-Sign Detection}

The second perception module employs a YOLO-based object detector to
identify traffic signs encountered during platoon operation. Unlike lane
detection, which is based on classical computer vision, traffic-sign
recognition is formulated as a supervised machine-learning problem.

Given an input image $I(k)$, the detector produces

\begin{equation}
\mathcal{D}(I)
=
\left\{
(b_i,c_i,p_i)
\right\}_{i=1}^{N_d},
\label{eq:yolo_output}
\end{equation}
where $b_i$ denotes the bounding box, $c_i$ denotes the predicted traffic-sign class, $p_i$ denotes the confidence score, and $N_d$ denotes the total number of detections.



Only detections satisfying

\begin{equation}
p_i\ge\tau
\label{eq:confidence}
\end{equation}
are considered valid, where $\tau$ denotes the confidence threshold.

For this experiment, the implemented detector recognizes two traffic-sign classes, $\mathcal{C}_{\mathrm{sign}}=\{\mathrm{LEFT},\mathrm{STOP}\}$.

The predicted traffic-sign class is determined by

\begin{equation}
\hat{c}
=
\arg\max_i p_i.
\label{eq:prediction}
\end{equation}

To reduce false detections caused by isolated predictions, the detected
traffic sign must be consistently observed over consecutive frames before
being accepted as a valid navigation command.

\subsubsection{Decision Fusion and Command Generation}

The outputs of the lane detection module and the traffic-sign detector
are combined to generate the final navigation command. Under normal
driving conditions, the lane-following controller continuously guides
the vehicle along the road center while the traffic-sign detector
monitors the surrounding environment for navigation instructions.

The final command generated by the leader is represented by

\begin{equation}
C(k)
=
f
\left(
e_{\mathrm{lane}}(k),
\hat{c}(k)
\right),
\label{eq:command}
\end{equation}

where

\begin{equation}
C(k)
\in
\{
\mathrm{FORWARD},
\mathrm{LEFT},
\mathrm{STOP}
\}.
\label{eq:command_set}
\end{equation}

In the absence of a valid traffic-sign detection, the leader continues
normal lane-following operation and generates the \texttt{FORWARD}
command. Detection of a validated \texttt{LEFT} sign causes the leader
to execute the corresponding turning maneuver and transmit the
\texttt{LEFT} command to all active follower vehicles. Likewise,
detection of a validated \texttt{STOP} sign causes the leader to halt
and broadcast the \texttt{STOP} command.

It is important to note that the \texttt{FORM} and \texttt{REFORM}
commands are not generated by the perception system. Instead, they are
produced by the dynamic platoon management algorithm described in
Section~III-E whenever a vehicle joins or leaves the platoon.

\subsection{Follower Perception and Tracking}
\label{subsec:follower_tracking}

\begin{figure}[!t]
\centering
\includegraphics[width=0.95\columnwidth]{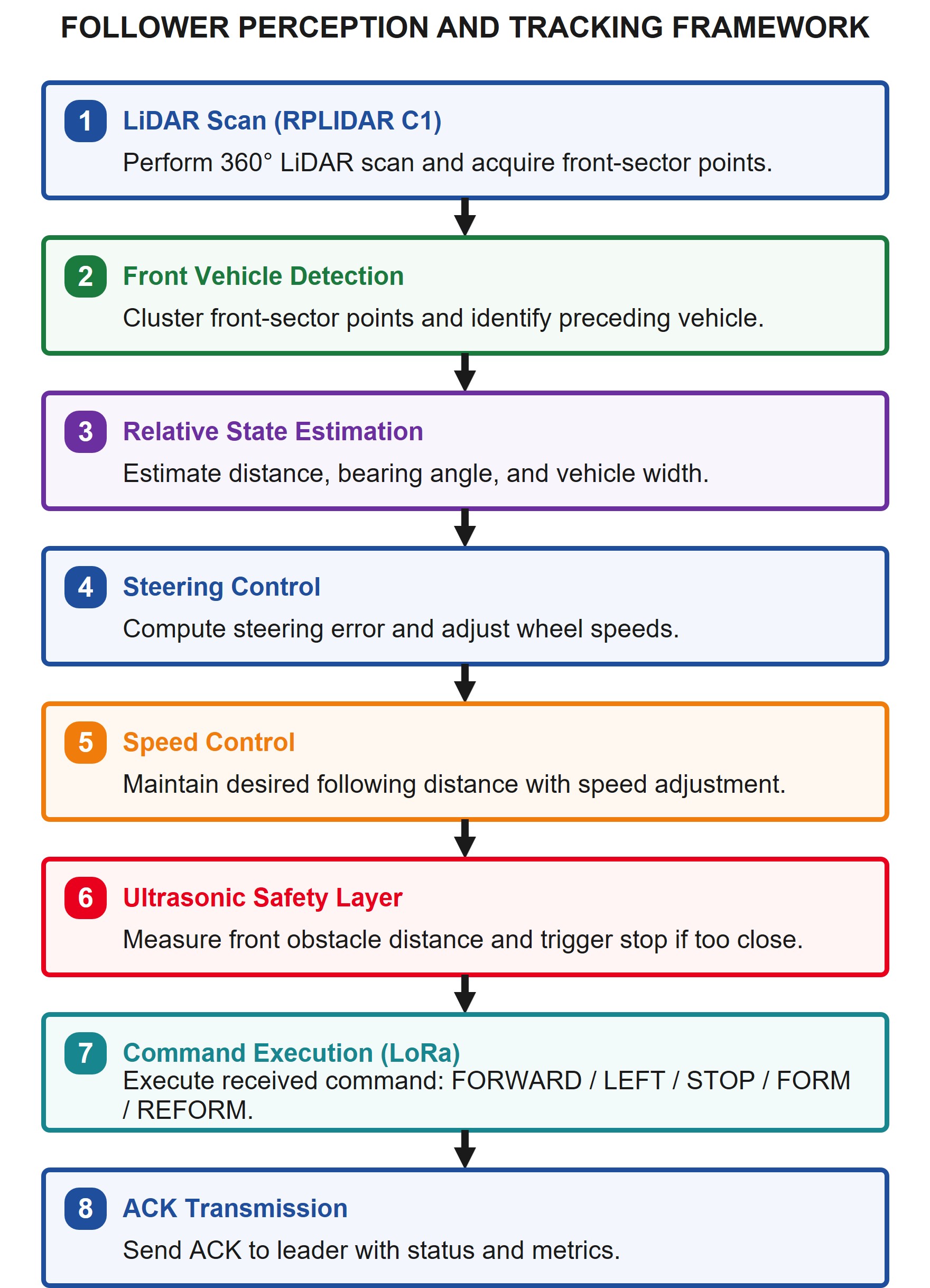}
\caption{Follower perception and tracking framework. LiDAR measurements are processed to estimate the preceding vehicle's relative distance and bearing. The steering and longitudinal controllers generate differential motor commands, while the ultrasonic sensor provides an emergency safety override. Received LoRa commands modify the tracking behavior according to the current platoon state.}
\label{fig:follower_tracking}
\end{figure}

Unlike the leader vehicle, the follower vehicles do not perform lane
detection or traffic-sign recognition. Instead, each follower
autonomously tracks its preceding vehicle using a two-dimensional LiDAR
sensor while simultaneously regulating the inter-vehicle spacing through
closed-loop motion control. The received navigation commands from the
leader determine the desired maneuver, whereas the LiDAR continuously
updates the steering and speed required to accurately reproduce the
trajectory of the preceding vehicle. An ultrasonic sensor provides an
additional safety layer by overriding the motion controller whenever a
potential collision is detected. The overall follower perception and
tracking framework is illustrated in
Fig.~\ref{fig:follower_tracking}.

\subsubsection{LiDAR-Based Preceding Vehicle Detection}

Each follower continuously acquires a $360^\circ$ LiDAR scan and
extracts the measurements corresponding to the forward field of view.
Only points located within the predefined frontal angular sector are
considered for vehicle tracking.

Let

\begin{equation}
\mathcal{L}(k)
=
\left\{
(r_j,\alpha_j)
\right\}_{j=1}^{N}
\label{eq:lidar_points}
\end{equation}
denote the LiDAR scan at time instant $k$, where $r_j$ and
$\alpha_j$ represent the measured distance and bearing angle of the
$j$th point, respectively.

The candidate target set is

\begin{equation}
\mathcal{L}_f(k)
=
\left\{
(r_j,\alpha_j)
\in
\mathcal{L}(k)
:
|\alpha_j|
\le
\alpha_{\max}
\right\},
\label{eq:front_sector}
\end{equation}
where $\alpha_{\max}$ denotes the maximum frontal tracking angle.

Among the detected points, the preceding vehicle is represented by the
cluster satisfying the minimum point requirement and the allowable
distance range.

\subsubsection{Relative Position Estimation}

Once the preceding vehicle has been identified, its relative distance
and bearing are estimated.

The relative distance is computed as

\begin{equation}
d_i(k)
=
\frac{1}{N_c}
\sum_{j=1}^{N_c}
r_j,
\label{eq:cluster_distance}
\end{equation}
where $N_c$ denotes the number of points belonging to the detected
vehicle cluster.

Similarly, the relative bearing angle is

\begin{equation}
\phi_i(k)
=
\frac{1}{N_c}
\sum_{j=1}^{N_c}
\alpha_j.
\label{eq:cluster_angle}
\end{equation}

The estimated distance and bearing constitute the primary feedback
signals used by the steering and longitudinal controllers.

\subsubsection{Steering Control}

The steering controller minimizes the relative bearing angle by
differentially adjusting the left and right motor velocities. The detailed mathematical explaination illustrates in section \ref{subsubsecDSM}. When the estimated bearing angle approaches zero, the steering
correction gradually disappears and both wheels rotate at identical
speed, thereby maintaining straight-line motion.















\subsubsection{Ultrasonic Safety Layer}

An ultrasonic sensor provides an independent short-range safety
mechanism for collision prevention. Consequently, the ultrasonic sensor serves as the final safety layer of
the proposed autonomous follower controller. Section \ref{subsubSC} explained details about safely constraints.







\subsubsection{Execution of Received Commands}

The follower continuously executes the validated commands received from
the leader through the LoRa communication subsystem. Let

\begin{equation}
C(k)
\in
\{
\mathrm{FORWARD},
\mathrm{LEFT},
\mathrm{STOP},
\mathrm{FORM},
\mathrm{REFORM}
\}
\label{eq:follower_command}
\end{equation}
denote the received command.

The command execution function received by follower vehicle is represented by

\begin{equation}
u(k)
=
g
\left(
C(k),
d_i(k),
\phi_i(k)
\right),
\label{eq:command_execution}
\end{equation}
where the motion controller combines the received command with the
real-time LiDAR measurements.

The \texttt{FORWARD} command activates continuous LiDAR-based tracking.
The \texttt{LEFT} command initiates the predefined turning maneuver,
after which normal tracking resumes. The \texttt{STOP} command halts the
vehicle until a new navigation command is received. The
\texttt{FORM} and \texttt{REFORM} commands update the follower's
preceding-vehicle assignment during dynamic platoon joining and leaving,
respectively.

\subsection{Reliable LoRa Communication and Dynamic Platoon Management}
\label{subsec:lora_dynamic_management}

Reliable communication is required for distributing navigation commands,
collecting link-quality measurements, and coordinating changes in platoon
membership. In the proposed framework, all vehicles employ embedded
RYLR896 LoRa transceivers. The leader communicates directly with every
active follower, whereas each follower physically tracks only its
currently assigned preceding vehicle. Therefore, the wireless
communication topology and the physical tracking topology are modeled
separately.

Let the set of possible follower addresses be

\begin{equation}
\mathcal{A}_{F}
=
\left\{
2,3
\right\},
\label{eq:follower_addresses}
\end{equation}
where address 2 corresponds to the dynamically joining follower
$V_{F_1}$ and address 3 corresponds to the permanent rear follower
$V_{F_2}$.

The set of active follower addresses at communication round $k$ is

\begin{equation}
\mathcal{M}(k)
\subseteq
\mathcal{A}_{F}.
\label{eq:active_member_set}
\end{equation}

Initially,

\begin{equation}
\mathcal{M}(0)
=
\left\{
3
\right\},
\label{eq:initial_active_member}
\end{equation}

because only the leader and $V_{F_2}$ participate in the initial
two-vehicle platoon.

\subsubsection{Leader-Centered Communication Topology}



The LoRa communication network is modeled as a communication subgraph of
the overall platoon graph defined in (\ref{eq:platoon_graph}), i.e.,

\begin{equation}
\mathcal{G}_{c}(k)
=
\left(
\mathcal{V}(k),
\mathcal{E}_{c}(k)
\right),
\label{eq:communication_graph}
\end{equation}
where

\begin{equation}
\mathcal{E}_{c}(k)
\subseteq
\mathcal{E}(k),
\label{eq:communication_subgraph}
\end{equation}
and the communication-edge set is

\begin{equation}
\mathcal{E}_{c}(k)
=
\left\{
(V_L,V_i),(V_i,V_L)
\; \middle| \;
i\in\mathcal{M}(k)
\right\}.
\label{eq:communication_edges}
\end{equation}

Thus, the leader transmits commands directly to every active follower,
and each follower returns an acknowledgment directly to the leader.
Follower-to-follower LoRa communication is not required for normal
platoon operation.

For a three-vehicle platoon, the communication adjacency matrix is

\begin{equation}
\mathbf{A}_{c}
=
\begin{bmatrix}
0 & 1 & 1\\
1 & 0 & 0\\
1 & 0 & 0
\end{bmatrix},
\label{eq:communication_adjacency}
\end{equation}
where the vehicle ordering is
$\{V_L,V_{F_1},V_{F_2}\}$. Here rows mean sender and columns mean receiver.

\subsubsection{Physical Predecessor-Following Topology}

The physical tracking topology is represented by

\begin{equation}
\mathcal{G}_{p}(k)
=
\left(
\mathcal{V}(k),
\mathcal{E}_{p}(k)
\right),
\label{eq:physical_graph}
\end{equation}
where an edge $(V_j,V_i)\in\mathcal{E}_{p}(k)$ indicates that follower
$V_i$ physically tracks vehicle $V_j$ using LiDAR.

In the initial two-vehicle configuration,

\begin{equation}
\mathcal{E}_{p}^{(0)}
=
\left\{
(V_L,V_{F_2})
\right\}.
\label{eq:initial_tracking_edges}
\end{equation}

After $V_{F_1}$ joins the platoon,

\begin{equation}
\mathcal{E}_{p}^{(1)}
=
\left\{
(V_L,V_{F_1}),
(V_{F_1},V_{F_2})
\right\}.
\label{eq:joined_tracking_edges}
\end{equation}

After $V_{F_1}$ leaves,

\begin{equation}
\mathcal{E}_{p}^{(2)}
=
\left\{
(V_L,V_{F_2})
\right\}.
\label{eq:reformed_tracking_edges}
\end{equation}

The predecessor-assignment function is therefore

\begin{equation}
\Pi_i(k)
=
\begin{cases}
V_L,
&
i=F_1
\text{ and }
V_{F_1}\in\mathcal{V}(k),
\\
V_{F_1},
&
i=F_2
\text{ and }
V_{F_1}\in\mathcal{V}(k),
\\
V_L,
&
i=F_2
\text{ and }
V_{F_1}\notin\mathcal{V}(k).
\end{cases}
\label{eq:predecessor_assignment}
\end{equation}

This distinction ensures that the communication model correctly reflects
the direct leader-to-follower LoRa links, while the physical model
captures the actual predecessor-tracking formation.

\subsubsection{LoRa Command Packet Model}

At communication round $k$, the leader generates a command

\begin{equation}
C(k)
\in
\mathcal{C},
\label{eq:lora_command_variable}
\end{equation}
where

\begin{equation}
\mathcal{C}
=
\left\{
\texttt{FORWARD},
\texttt{LEFT},
\texttt{STOP},
\texttt{FORM},
\texttt{REFORM}
\right\}.
\label{eq:complete_command_set}
\end{equation}

The leader-to-follower packet is represented by

\begin{equation}
P_{L\rightarrow i}(k)
=
\left[
ID_L,
ID_i,
S(k),
C(k),
f(k)
\right],
\label{eq:leader_packet}
\end{equation}
where $ID_L$ and $ID_i$ denote the leader and follower addresses,
respectively, $S(k)$ is the sequence number, and $f(k)$ is the active
LoRa frequency.

The sequence number evolves according to

\begin{equation}
S(k+1)
=
S(k)+1.
\label{eq:sequence_update}
\end{equation}

Sequence information enables the system to associate each acknowledgment
with the corresponding command and suppress duplicate execution.

\subsubsection{Acknowledgment and Link Monitoring}

After receiving and validating a command, follower $i$ returns

\begin{equation}
P_{i\rightarrow L}^{\mathrm{ACK}}(k)
=
\left[
ID_i,
S(k),
C(k),
\texttt{ACK}
\right].
\label{eq:ack_packet}
\end{equation}

The acknowledgment indicator is

\begin{equation}
a_i(k)
=
\begin{cases}
1,
&
\text{valid ACK received before }T_{\mathrm{ACK}},
\\
0,
&
\text{ACK timeout}.
\end{cases}
\label{eq:ack_indicator}
\end{equation}
where $T_{ACK}$ defines how long the leader will wait for an ACK packet after transmitting a command.

The round-trip time is measured as

\begin{equation}
RTT_i(k)
=
t_{i,\mathrm{ACK}}(k)
-
t_{L,\mathrm{TX}}(k),
\label{eq:communication_rtt}
\end{equation}
where $t_{L,\mathrm{TX}}(k)$ is the leader transmission time and
$t_{i,\mathrm{ACK}}(k)$ is the corresponding ACK reception time.

The packet-delivery ratio over an observation window containing $W_c$
transmissions is

\begin{equation}
PDR_i(k)
=
\frac{1}{W_c}
\sum_{\ell=k-W_c+1}^{k}
a_i(\ell),
\label{eq:window_pdr}
\end{equation}
and the packet-loss ratio is

\begin{equation}
PLR_i(k)
=
1-PDR_i(k).
\label{eq:window_plr}
\end{equation}

The instantaneous communication state of follower $i$ is summarized by

\begin{equation}
\begin{aligned}
\boldsymbol{\psi}_i(k)
=
\big[
&a_i(k),\; RSSI_i(k),\; SNR_i(k),\\
&RTT_i(k),\; PDR_i(k),\; PLR_i(k)
\big]^{T}.
\end{aligned}
\label{eq:communication_state_vector}
\end{equation}

These measurements are used both for communication-performance
evaluation and for the jammer-detection mechanism presented in
Section~\ref{subsec:jammer_hopping}.

\subsubsection{Normal Command Dissemination}

During ordinary operation, the leader transmits one command to each
currently active follower,

\begin{equation}
\forall i\in\mathcal{M}(k):
\qquad
V_L
\xrightarrow{\,C(k)\,}
V_i.
\label{eq:command_dissemination}
\end{equation}

The normal heartbeat command is \texttt{FORWARD}. Therefore,

\begin{equation}
C(k)
=
\texttt{FORWARD}
\label{eq:normal_forward_command}
\end{equation}
unless a validated traffic sign, emergency condition, or platoon
membership event requires another command.

The \texttt{LEFT} command is generated only after a validated left-turn
event, and the \texttt{STOP} command is generated only after a validated
stop condition. The commands \texttt{FORM} and \texttt{REFORM} are
generated exclusively by the dynamic platoon-management protocol.

\subsubsection{Dynamic Join Protocol}

Follower $V_{F_1}$ is initially outside the platoon and remains stopped for this experiment.
To request membership, it transmits

\begin{equation}
P_{\mathrm{join}}
=
\left[
ID_{F_1},
\texttt{JOIN\_REQ}
\right].
\label{eq:join_request}
\end{equation}

If the request is accepted, the leader replies with

\begin{equation}
P_{\mathrm{join}}^{\mathrm{accept}}
=
\left[
ID_L,
ID_{F_1},
\texttt{JOIN\_ACCEPT}
\right].
\label{eq:join_accept}
\end{equation}

Follower $V_{F_1}$ confirms the transaction through

\begin{equation}
P_{\mathrm{join}}^{\mathrm{ack}}
=
\left[
ID_{F_1},
\texttt{JOIN\_ACK}
\right].
\label{eq:join_ack}
\end{equation}

Following successful acknowledgment, the active-member set becomes

\begin{equation}
\mathcal{M}(k^{+})
=
\mathcal{M}(k)
\cup
\left\{
2
\right\}.
\label{eq:active_set_after_join}
\end{equation}

The leader then sends \texttt{FORM} to $V_{F_1}$ and
\texttt{REFORM} to $V_{F_2}$. The corresponding physical predecessor
assignments become

\begin{equation}
\Pi_{F_1}(k^{+})
=
V_L,
\qquad
\Pi_{F_2}(k^{+})
=
V_{F_1}.
\label{eq:predecessors_after_join}
\end{equation}



\subsubsection{Dynamic Leave and Reformation Protocol}

When $V_{F_1}$ intends to leave, it transmits

\begin{equation}
P_{\mathrm{leave}}
=
\left[
ID_{F_1},
\texttt{LEAVE\_REQ}
\right].
\label{eq:leave_request}
\end{equation}

The leader responds with

\begin{equation}
P_{\mathrm{leave}}^{\mathrm{accept}}
=
\left[
ID_L,
ID_{F_1},
\texttt{LEAVE\_ACCEPT}
\right],
\label{eq:leave_accept}
\end{equation}
and $V_{F_1}$ completes the transaction using

\begin{equation}
P_{\mathrm{leave}}^{\mathrm{ack}}
=
\left[
ID_{F_1},
\texttt{LEAVE\_ACK}
\right].
\label{eq:leave_ack}
\end{equation}

The leader subsequently removes address 2 from the active-member set,

\begin{equation}
\mathcal{M}(k^{+})
=
\mathcal{M}(k)
\setminus
\left\{
2
\right\},
\label{eq:active_set_after_leave}
\end{equation}

and sends \texttt{REFORM} to $V_{F_2}$.

The predecessor of the rear follower is then restored as

\begin{equation}
\Pi_{F_2}(k^{+})
=
V_L.
\label{eq:predecessor_after_leave}
\end{equation}










\subsubsection{Connectivity Requirement}

After every platoon formation or reformation event, the physical
predecessor-following topology must remain connected so that every
active follower has a valid preceding vehicle to track. The physical
tracking graph is represented as equation (\ref{eq:physical_graph}), where $\mathcal{V}(k)$ denotes the active vehicle set and
$\mathcal{E}_p(k)$ denotes the set of physical predecessor-following
edges.


For a three-vehicle platoon after the joining operation,

\[
V_L
\longrightarrow
V_{F_1}
\longrightarrow
V_{F_2},
\]

the corresponding adjacency matrix is

\begin{equation}
\mathbf A_p=
\begin{bmatrix}
0 & 1 & 0\\
1 & 0 & 1\\
0 & 1 & 0
\end{bmatrix},
\label{eq:adjacency}
\end{equation}
where each element $a_{ij}=1$ indicates that vehicles $i$ and $j$
are directly connected in the physical tracking topology, while
$a_{ij}=0$ indicates no direct connection.

The corresponding degree matrix is

\begin{equation}
\mathbf D_p=
\begin{bmatrix}
1 & 0 & 0\\
0 & 2 & 0\\
0 & 0 & 1
\end{bmatrix},
\label{eq:degree}
\end{equation}
where each diagonal element equals the number of neighboring vehicles.

The Laplacian matrix of the physical tracking graph is therefore

\begin{equation}
\mathbf L_p(k)
=
\mathbf D_p(k)
-
\mathbf A_p(k),
\label{eq:laplacian}
\end{equation}

which, for the above platoon configuration, becomes

\begin{equation}
\mathbf L_p=
\begin{bmatrix}
1 & -1 & 0\\
-1 & 2 & -1\\
0 & -1 & 1
\end{bmatrix},
\label{eq:laplacian_example}
\end{equation}
where positive diagonal values represent the number of direct neighbors, $-1$ indicates that two vehicles are directly connected, and $0$ indicates that no direct connection exists between the corresponding vehicles.

Graph connectivity is verified using the algebraic connectivity,
defined by the second-smallest eigenvalue of the Laplacian matrix.
The physical platoon remains connected if

\begin{equation}
\lambda_2(\mathbf L_p(k))>0,
\label{eq:connectivity}
\end{equation}
where $\lambda_2(\cdot)$ denotes the second-smallest eigenvalue.
A positive value indicates that every active follower is connected
to the platoon through at least one valid predecessor.

Consequently, every join or leave operation must satisfy

\begin{equation}
\mathcal G_p(k^+)
\text{ is connected},
\label{eq:connected_after_transition}
\end{equation}
thereby guaranteeing that each follower can immediately determine a
valid predecessor after the topology update.

\subsection{JATNet-Based Wireless Jammer Detection and Adaptive
Frequency Hopping}
\label{subsec:jammer_hopping}

Reliable wireless communication is essential for maintaining coordinated
platoon operation. Intentional radio-frequency interference can degrade
the received signal quality, increase packet latency, prevent
acknowledgment reception, and ultimately interrupt command dissemination
between the leader and follower vehicles. To improve communication
resilience, the proposed framework integrates a jamming-aware dual-stream
neural network, referred to as JATNet, with an adaptive frequency-hopping
mechanism. In contrast to single-feature thresholding and conventional
classifiers that process all communication measurements identically,
JATNet separately learns radio-quality and communication-reliability
representations and combines them through reliability-guided feature
gating.

\subsubsection{Wireless Jammer Model}

A programmable NI USRP-2901 software-defined radio configured using GNU
Radio Companion is employed to generate controlled wireless interference
during the experiments. The jammer produces Gaussian noise centered near
the active LoRa operating frequency. Its transmitted signal is modeled as

\begin{equation}
j(t)=A_j n(t),
\label{eq:jammer_signal}
\end{equation}

where $A_j$ denotes the jammer amplitude and $n(t)$ is a zero-mean
Gaussian random process. Consequently, the signal received by follower
$i$ is expressed as

\begin{equation}
r_i(t)=h_i(t)s(t)+j(t)+w_i(t),
\label{eq:received_signal}
\end{equation}

where $h_i(t)$ represents the wireless channel coefficient, $s(t)$ is the
desired LoRa signal, and $w_i(t)$ denotes receiver noise. The jammer
center frequency, transmit gain, and noise amplitude can be adjusted
through the GNU Radio interface, enabling controlled evaluation under
different interference strengths.

\subsubsection{Communication Feature Engineering}

JATNet does not rely on a single instantaneous RSSI or SNR threshold.
Instead, the leader continuously constructs a multidimensional feature
representation from the communication measurements associated with each
follower. The basic measurement vector is

\begin{equation}
\mathbf{x}_i(k)=
\begin{bmatrix}
a_i(k) &
R_i(k) &
S_i(k) &
T_i(k)
\end{bmatrix}^{\mathrm T},
\label{eq:basic_comm_features}
\end{equation}

where $a_i(k)$ is the ACK-success indicator, $R_i(k)$ is RSSI, $S_i(k)$
is SNR, and $T_i(k)$ is RTT at communication round $k$.

To capture short-term channel behavior, rolling statistical features are
computed over the most recent $W=5$ communication rounds. For a generic
measurement $q_i(k)$, where
$q_i(k)\in\{R_i(k),S_i(k),T_i(k)\}$, the rolling mean is

\begin{equation}
\bar q_i^{(W)}(k)
=
\frac{1}{N_k}
\sum_{\ell=\max(1,k-W+1)}^{k}q_i(\ell),
\label{eq:rolling_mean}
\end{equation}

where $N_k=\min(W,k)$. The corresponding short-term variation is
represented by the rolling standard deviation

\begin{equation}
\sigma_{q_i}^{(W)}(k)
=
\sqrt{
\frac{1}{N_k-1}
\sum_{\ell=k-N_k+1}^{k}
\left(q_i(\ell)-\bar q_i^{(W)}(k)\right)^2
}.
\label{eq:rolling_std}
\end{equation}

The instantaneous change in each communication measurement is also
included:

\begin{equation}
\Delta q_i(k)=q_i(k)-q_i(k-1).
\label{eq:feature_change}
\end{equation}

Communication reliability is represented using the ACK-failure
indicator

\begin{equation}
\ell_i(k)=1-a_i(k),
\label{eq:ack_failure}
\end{equation}

the consecutive ACK-failure count, and the recent packet-loss rate
calculated over a ten-round window:

\begin{equation}
\widehat{\mathrm{PLR}}_i^{(10)}(k)
=
\frac{1}{N_{10}}
\sum_{\ell=k-N_{10}+1}^{k}\ell_i(\ell),
\qquad
N_{10}=\min(10,k).
\label{eq:rolling_plr}
\end{equation}

The minimum recent SNR and maximum recent RTT are additionally included
to capture severe short-duration degradation:

\begin{align}
S_{i,\min}^{(10)}(k)
&=
\min_{\ell\in\mathcal W_{10}(k)}S_i(\ell),
\label{eq:min_snr}
\\
T_{i,\max}^{(10)}(k)
&=
\max_{\ell\in\mathcal W_{10}(k)}T_i(\ell).
\label{eq:max_rtt}
\end{align}

Missing-value indicators are retained for RSSI, SNR, and RTT because an
unavailable measurement may itself indicate packet loss or severe
interference. Missing radio measurements are replaced with predefined
poor-link values while the corresponding binary missingness indicators
allow the model to distinguish missing data from genuine low-valued
measurements.



The complete engineered feature vector is partitioned into
radio-quality and communication-reliability components:

\begin{equation}
\mathbf{z}_i(k)=
\left[
\mathbf{z}_i^{\mathrm{radio}}(k);
\mathbf{z}_i^{\mathrm{rel}}(k)
\right]
\in\mathbb{R}^{22},
\label{eq:complete_feature_vector}
\end{equation}
where $\mathbf{z}_{i}^{\,\mathrm{radio}}$ contains radio-quality,
temporal-average, variation, and degradation features, whereas
$\mathbf{z}_{i}^{\,\mathrm{rel}}$ contains ACK, packet-loss,
failure-streak, and missingness features.

The 14-dimensional radio-quality vector is defined as

\begin{equation}
\mathbf{z}_i^{\mathrm{radio}}(k)=
\left[
\begin{array}{c}
R_i(k),\,
S_i(k),\,
T_i(k),\,
\bar{R}_i^{(5)}(k),\\
\bar{S}_i^{(5)}(k),\,
\bar{T}_i^{(5)}(k),\
\sigma_{R_i}^{(5)}(k),\,
\sigma_{S_i}^{(5)}(k),\\
\sigma_{T_i}^{(5)}(k),\,
\Delta R_i(k),\,
\Delta S_i(k),\,
\Delta T_i(k),\\
S_{i,\min}^{(10)}(k),\,
T_{i,\max}^{(10)}(k)
\end{array}
\right]^{\mathrm T}.
\label{eq:radio_feature_vector}
\end{equation}

The 8-dimensional reliability vector is

\begin{equation}
\mathbf{z}_i^{\mathrm{rel}}(k)=
\left[
\begin{array}{c}
a_i(k),\,
m_{R_i}(k),\,
m_{S_i}(k),\,
m_{T_i}(k),\,
\ell_i(k),\\
\bar a_i^{(5)}(k),\,
c_i^{\mathrm{fail}}(k),\,
\widehat{\mathrm{PLR}}_i^{(10)}(k)
\end{array}
\right]^{\mathrm T},
\label{eq:reliability_feature_vector}
\end{equation}
where $m_{R_i}$, $m_{S_i}$, and $m_{T_i}$ denote the
binary missing-value indicators for RSSI, SNR, and RTT,
respectively, $\bar a_i^{(5)}$ is the five-round ACK-success
rate, and $c_i^{\mathrm{fail}}$ is the consecutive ACK-failure
count.

\subsubsection{Proposed JATNet Architecture}

JATNet processes the engineered communication features through two
specialized neural streams. The radio-quality stream receives the
continuous signal and latency features and generates a latent
representation

\begin{equation}
\mathbf{h}_{i}^{r}
=
f_r\!\left(
\mathbf{z}_{i}^{\,\mathrm{radio}}
\right),
\label{eq:radio_stream}
\end{equation}

where $f_r(\cdot)$ consists of fully connected layers, rectified linear
unit activations, batch normalization, and dropout.

In parallel, the reliability stream processes ACK behavior,
packet-loss-related variables, and missingness indicators:

\begin{equation}
\mathbf{h}_{i}^{\ell}
=
f_{\ell}\!\left(
\mathbf{z}_{i}^{\,\mathrm{rel}}
\right).
\label{eq:reliability_stream}
\end{equation}

A reliability-guided gate is generated using

\begin{equation}
\mathbf{g}_i
=
\sigma
\left(
\mathbf{W}_g\mathbf{h}_{i}^{\ell}
+
\mathbf{b}_g
\right),
\label{eq:reliability_gate}
\end{equation}

where $\sigma(\cdot)$ is the element-wise sigmoid function. The gate
modulates the radio representation as

\begin{equation}
\widetilde{\mathbf{h}}_{i}^{r}
=
\mathbf{h}_{i}^{r}
\odot
\mathbf{g}_i,
\label{eq:gated_radio}
\end{equation}

where $\odot$ denotes element-wise multiplication. This operation allows
communication-reliability evidence to emphasize or suppress selected
radio-quality features.

\begin{figure*}[!t]
    \centering
    \includegraphics[
        width=\textwidth
    ]{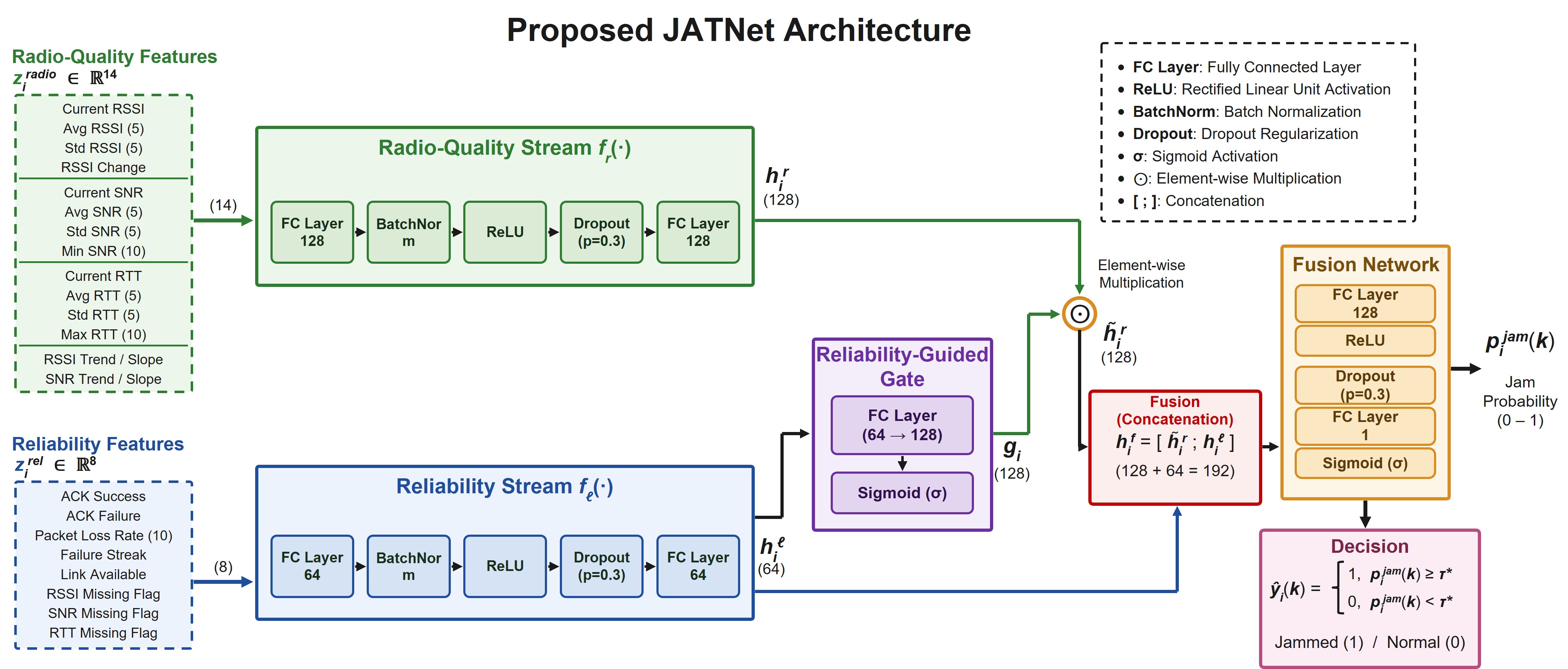}
    \caption{Proposed JATNet dual-stream architecture for jammer detection. The radio-quality and reliability feature vectors are independently encoded into 128- and 64-dimensional representations, respectively. The reliability representation generates a 128-dimensional sigmoid gate that adaptively filters the radio representation through element-wise multiplication. The gated radio representation is concatenated with the reliability representation to form a 192-dimensional fusion vector, which is processed by the fusion network to estimate the jamming probability and determine the normal or jammed communication state.}
    \label{fig:jatnet_architecture}
\end{figure*}

The gated radio representation and reliability representation are then
concatenated:

\begin{equation}
\mathbf{h}_{i}^{f}
=
\left[
\widetilde{\mathbf{h}}_{i}^{r};
\mathbf{h}_{i}^{\ell}
\right],
\label{eq:feature_fusion}
\end{equation}

and processed by a fusion layer to estimate the probability of jamming:

\begin{equation}
p_i^{\mathrm{jam}}(k)
=
\sigma
\left(
\mathbf{w}_o^{\mathrm T}
f_f(\mathbf{h}_{i}^{f})
+
b_o
\right).
\label{eq:jatnet_probability}
\end{equation}

The binary prediction is obtained as

\begin{equation}
\widehat y_i(k)
=
\begin{cases}
1, & p_i^{\mathrm{jam}}(k)\geq \tau^\star,\\
0, & p_i^{\mathrm{jam}}(k)<\tau^\star,
\end{cases}
\label{eq:jatnet_decision}
\end{equation}

where $\widehat y_i=1$ represents the jammed class and
$\widehat y_i=0$ represents normal communication.

\subsubsection{Model Training and Threshold Selection}

The combined dataset is stratified into training and independent test
subsets using a 75:25 ratio. Within the training subset, 20\% of the
samples are reserved for validation. Several compact JATNet
configurations are evaluated using only the training and validation
samples. The selected architecture maximizes validation accuracy, with
F1-score and ROC-AUC used as additional selection criteria.

The network is trained using the binary cross-entropy loss

\begin{equation}
\mathcal L_{\mathrm{BCE}}
=
-\frac{1}{N}
\sum_{n=1}^{N}
\left[
y_n\log p_n+
(1-y_n)\log(1-p_n)
\right],
\label{eq:bce_loss}
\end{equation}

and the Adam optimizer. Early stopping and learning-rate reduction are
applied according to validation loss to reduce overfitting. Because the
dataset is approximately balanced, neither class weighting nor focal
loss is applied to the proposed model.

Instead of fixing the classification threshold at 0.5, the operating
threshold $\tau^\star$ is selected using the validation data:

\begin{equation}
\tau^\star
=
\arg\max_{\tau\in\mathcal T}
\operatorname{Acc}_{\mathrm{val}}(\tau),
\label{eq:threshold_selection}
\end{equation}

where $\mathcal T=\{0.10,0.105,\ldots,0.90\}$. Validation F1-score and
proximity to 0.5 are used as tie-breaking criteria. The independent test
set is not used for architecture or threshold selection.

\subsubsection{Multi-Round Jammer Verification}

To reduce unnecessary channel switching caused by isolated
misclassifications or temporary channel variations (wireless fading,
interference,
packet collision,
temporary noise), the leader verifies
the JATNet output over multiple communication rounds. Let $c(k)$ denote
the consecutive jammer-detection counter. It is updated as

\begin{equation}
c(k)
=
\begin{cases}
c(k-1)+1,
&
\widehat y_i(k)=1
\text{ for the required active links},
\\
0,
&
\text{otherwise}.
\end{cases}
\label{eq:jam_counter}
\end{equation}

Frequency hopping is initiated only when

\begin{equation}
c(k)\geq C_{\mathrm{th}},
\label{eq:trigger}
\end{equation}

where $C_{\mathrm{th}}$ is the implemented confirmation count. This
temporal verification separates persistent interference from brief
wireless fluctuations.

\subsubsection{Adaptive Frequency Hopping and Network Recovery}

The implemented communication system operates over two predefined LoRa
channels:

\begin{equation}
\mathcal F
=
\left\{
915~\mathrm{MHz},
916~\mathrm{MHz}
\right\}.
\label{eq:frequency_set}
\end{equation}

Upon confirmed jammer detection on the current channel, the leader
switches to the alternate channel according to

\begin{equation}
f_L(k+1)
=
\begin{cases}
916~\mathrm{MHz}, & f_L(k)=915~\mathrm{MHz},\\
915~\mathrm{MHz}, & f_L(k)=916~\mathrm{MHz}.
\end{cases}
\label{eq:leader_switch}
\end{equation}

This alternate-channel rule accurately represents the implemented
two-frequency system and does not require estimating a quality function
for several candidate channels.

The follower vehicles monitor the reception of valid leader packets. If
a follower receives no valid packet for a predefined communication-loss
interval $T_{\mathrm{loss}}$, it retunes to the alternate frequency:

\begin{equation}
f_i(k+1)
=
\begin{cases}
916~\mathrm{MHz}, & f_i(k)=915~\mathrm{MHz},\\
915~\mathrm{MHz}, & f_i(k)=916~\mathrm{MHz}.
\end{cases}
\label{eq:follower_switch}
\end{equation}

After receiving a valid leader packet on the new channel, the follower
resumes normal command execution and acknowledgment transmission. This
distributed recovery procedure allows the platoon communication network
to re-establish synchronization even when the original channel becomes
temporarily unavailable.

\section{Experimental Setup} \label{sec:experimental_setup}
\subsection{Experimental Testbed}

The proposed autonomous platooning framework was experimentally validated using a custom-built multi-vehicle robotic testbed designed to emulate cooperative intelligent transportation systems under realistic operating conditions. The experimental platform consists of three autonomous robotic vehicles, a wireless communication infrastructure based on LoRa transceivers, and a programmable software-defined radio (SDR) jammer for evaluating communication resilience under intentional wireless interference. All experiments were performed on an indoor driving track with clearly marked lane boundaries, enabling repeatable evaluation of autonomous navigation, vehicle following, platoon management, and wireless communication performance.

\begin{figure*}[!t]
\centering
\includegraphics[width=\textwidth]{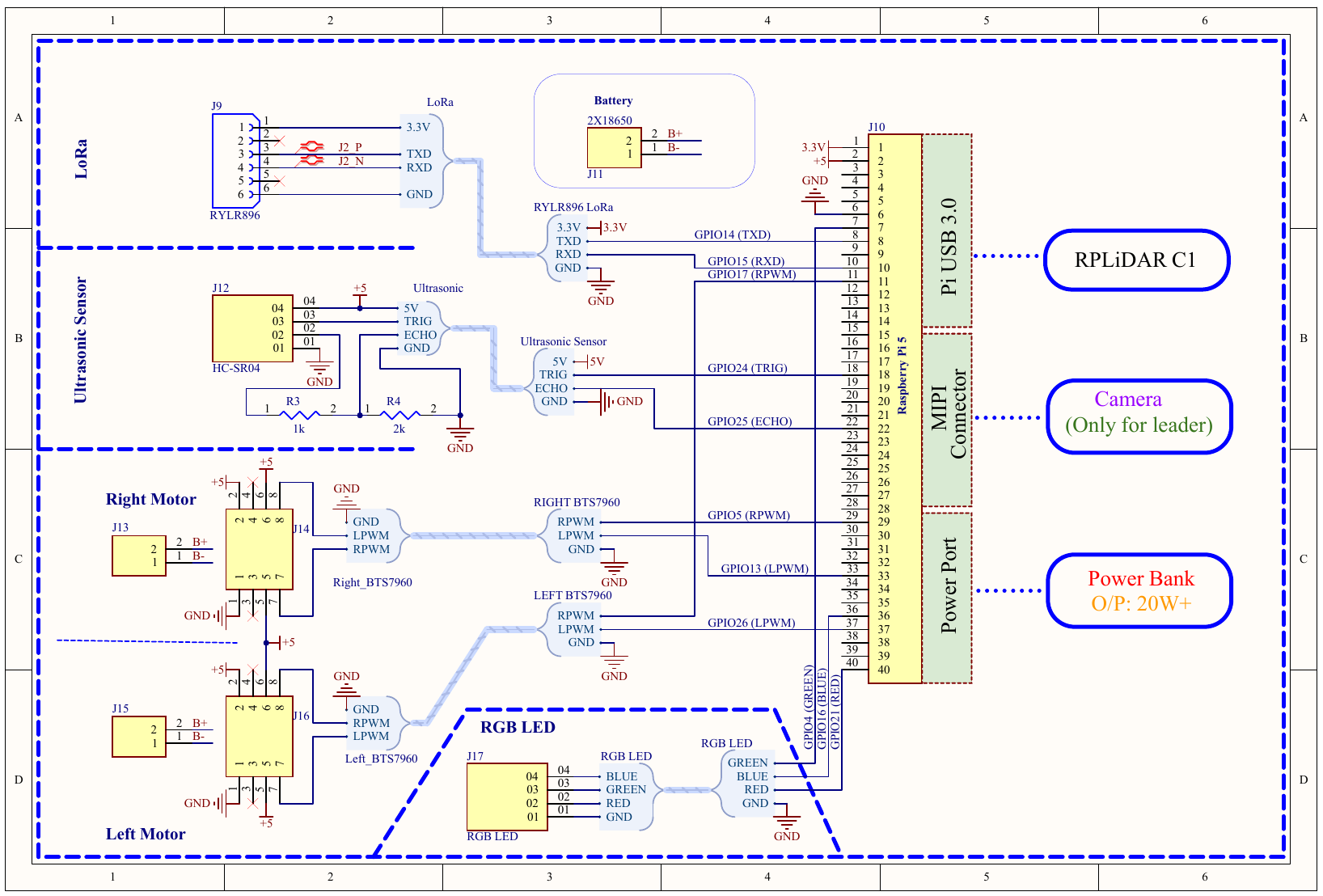}
\caption{Hardware configuration of the autonomous robotic vehicles used in the experimental testbed. The leader vehicle integrates an RGB camera for vision-based navigation, whereas the follower vehicles employ a 2D LiDAR sensor for autonomous front-vehicle tracking. Both platforms incorporate Raspberry Pi~5 embedded controllers, LoRa communication modules, ultrasonic sensors, and differential-drive motor systems.}
\label{fig:hardware_platform}
\end{figure*}

Each robotic vehicle was developed using a modular embedded architecture centered on a Raspberry Pi~5 single-board computer, which performs onboard sensing, decision-making, communication, and motion control in real time. The leader vehicle is equipped with an RGB camera for vision-based lane detection and traffic-sign recognition, an ultrasonic sensor for obstacle detection, a LoRa communication module for vehicle-to-vehicle (V2V) communication, and dual DC motors driven through BTS7960 motor drivers\cite{bugade2024bts7960}. The follower vehicles employ an identical embedded computing platform while replacing the camera-based perception module with a 2D LiDAR sensor for front-vehicle tracking and distance estimation. Each follower additionally incorporates an ultrasonic sensor to provide short-range collision avoidance and improve operational safety during platoon maneuvers. Fig. \ref{fig:hardware_platform} presents detailed hardware schematic.

All vehicles operate independently using onboard computation without relying on external processing or centralized control. Autonomous decision-making, perception, communication, and motor control are executed locally on each vehicle, while only essential navigation commands and status information are exchanged through the LoRa communication network. This distributed architecture closely resembles practical connected autonomous vehicle systems, where each vehicle independently perceives its surroundings while cooperatively coordinating with neighboring vehicles.

The experimental testbed was specifically designed to evaluate multiple aspects of autonomous platooning, including vision-based lane following, LiDAR-based vehicle tracking, dynamic platoon formation and reformation, LoRa communication reliability, JATNet-based wireless jammer detection, and adaptive frequency hopping under both normal communication and intentional wireless jamming conditions.

\subsection{Autonomous Platoon Configuration}

\begin{figure}[!t]
\centering
\includegraphics[width=\columnwidth]{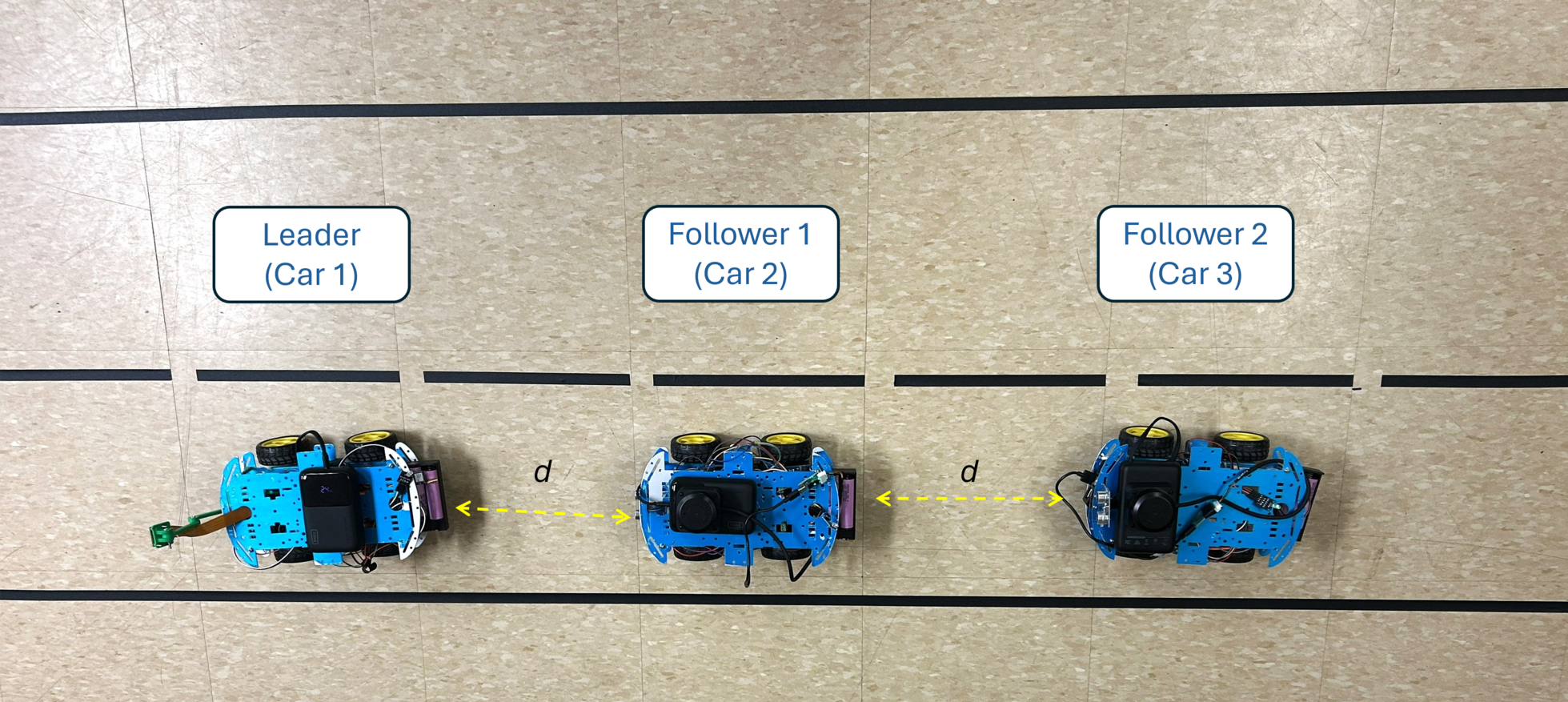}
\caption{Experimental autonomous platoon configuration consisting of one leader vehicle (Car~1) and two follower vehicles (Car~2 and Car~3). The desired inter-vehicle spacing $d$ is maintained using LiDAR-based vehicle tracking while navigation commands are broadcast from the leader through the LoRa communication network.}
\label{fig:platoon_configuration}
\end{figure}

The proposed autonomous vehicle platoon consists of one leader vehicle (Car~1) and two follower vehicles (Car~2 and Car~3) operating in a distributed leader--follower architecture, as illustrated in Fig.~\ref{fig:platoon_configuration}. During normal operation, the leader vehicle performs autonomous navigation by continuously detecting lane boundaries and recognizing traffic signs using its onboard vision system. The generated navigation commands are transmitted to the follower vehicles through the LoRa-based V2V communication network.

Unlike the leader vehicle, the follower vehicles do not independently perform environmental perception or path planning. Instead, each follower continuously estimates the relative position of its immediately preceding vehicle using a 2D LiDAR sensor and autonomously adjusts its steering angle and driving speed to maintain the desired platoon formation. Consequently, Follower~1 tracks the leader vehicle, whereas Follower~2 tracks Follower~1, resulting in a cascaded vehicle-following architecture that reduces sensing complexity while preserving stable platoon motion.

To ensure safe operation and communication reliability, each vehicle executes its sensing, control, and communication tasks independently on an onboard Raspberry Pi~5 without relying on centralized computation. Navigation commands, acknowledgment packets, synchronization messages, and platoon management information are exchanged exclusively through the LoRa communication network, enabling cooperative vehicle coordination with minimal communication overhead.

Throughout all experiments, a desired longitudinal spacing $d$ was maintained between consecutive vehicles. The LiDAR-based distance estimation and adaptive speed controller continuously regulated the inter-vehicle distance while the leader vehicle determined the global trajectory through vision-based lane following. This hierarchical control strategy allows the platoon to move cooperatively while maintaining formation stability, communication connectivity, and safe vehicle separation under both normal operating conditions and intentional wireless interference.

\subsection{Dynamic Platoon Formation and Reformation Experiment}

To validate the proposed dynamic platoon management framework, autonomous vehicle joining and leaving experiments were conducted under realistic operating conditions. Unlike conventional fixed platoons, the proposed system supports dynamic platoon reconfiguration while maintaining continuous autonomous navigation, wireless communication, and safe inter-vehicle spacing throughout the maneuver.

Initially, the platoon operates in its nominal configuration consisting of one leader vehicle and two follower vehicles moving cooperatively in the same lane. During normal operation, the leader vehicle continuously performs vision-based lane following and traffic-sign recognition while broadcasting navigation commands to the follower vehicles through the LoRa communication network. Simultaneously, each follower independently tracks its immediately preceding vehicle using the onboard 2D LiDAR sensor and regulates its steering angle and driving speed to maintain the desired inter-vehicle spacing.

To evaluate autonomous platoon formation, a joining request is initiated by the incoming vehicle through the LoRa communication network. After receiving the request, the leader vehicle coordinates the maneuver by creating a safe longitudinal gap while the remaining vehicles temporarily adjust their motion to accommodate the new vehicle. Guided by LiDAR-based vehicle tracking and continuous wireless communication, the joining vehicle performs an autonomous lane-change maneuver and merges into the platoon. Once the insertion is completed, the vehicles automatically update their relative positions and restore the desired inter-vehicle spacing without interrupting cooperative driving.

Following the successful formation experiment, autonomous platoon reformation is evaluated through a controlled leaving maneuver. Upon receiving a leaving request, the designated vehicle safely departs from the platoon by performing an autonomous lane-change maneuver while the remaining vehicles continue exchanging navigation commands through the LoRa communication network. The follower vehicles subsequently regulate their longitudinal positions using LiDAR measurements until the desired platoon spacing is re-established, thereby completing the platoon reformation process without requiring centralized coordination.

Throughout the entire experiment, all perception, communication, and control functions remained continuously active. Vision-based lane following guided the leader vehicle, LiDAR-based vehicle tracking maintained the relative spacing between vehicles, and the LoRa communication framework ensured reliable exchange of navigation commands, synchronization messages, acknowledgments, and platoon-management information. The successful execution of both joining and leaving maneuvers demonstrates the capability of the proposed framework to dynamically adapt the platoon topology while preserving stable vehicle following, communication reliability, and safe autonomous operation.

\begin{figure*}[!t]
\centering
\includegraphics[width=\textwidth]{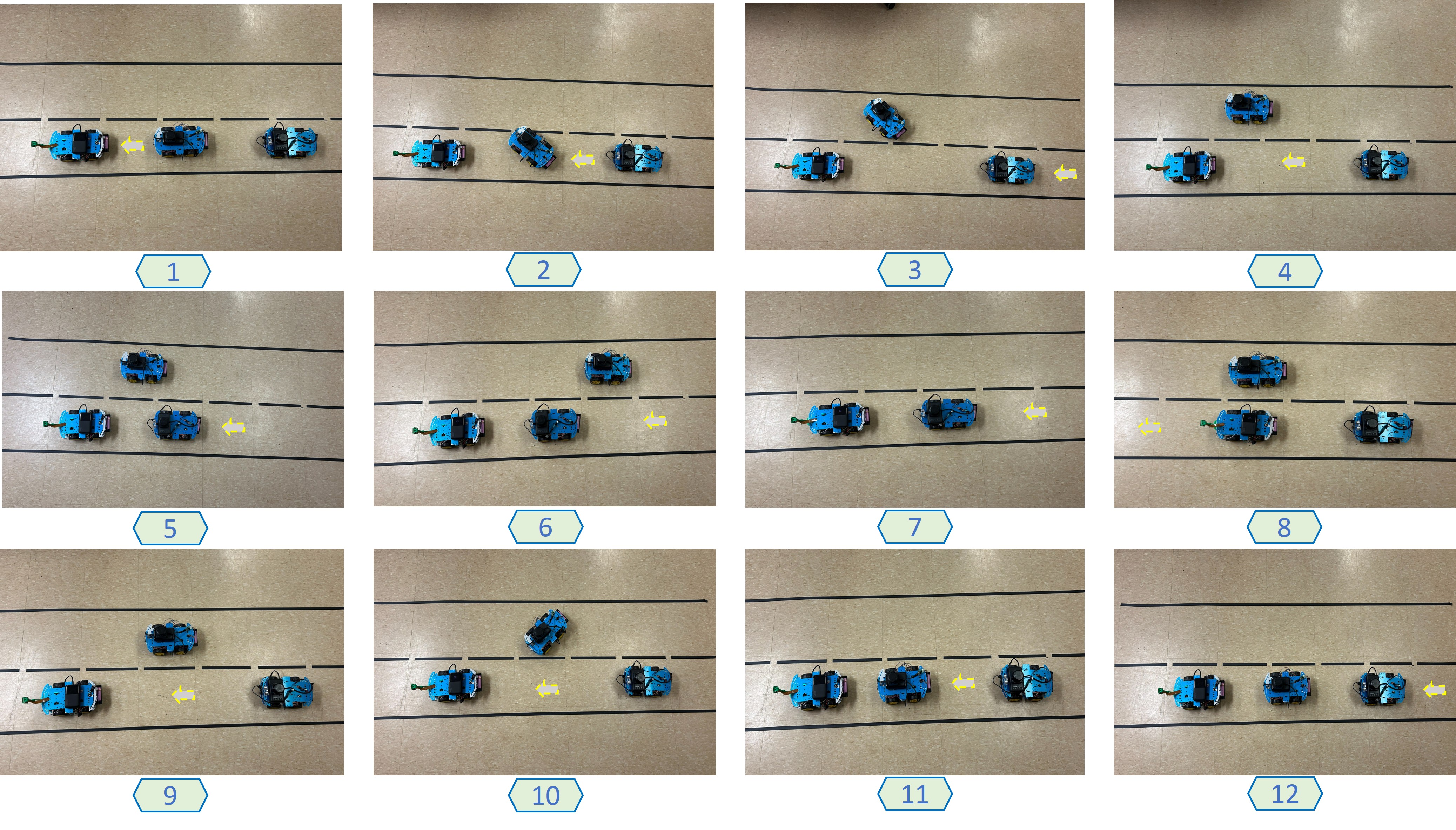}
\caption{Sequential snapshots illustrating the dynamic platoon formation and reformation experiment. The experiment begins with the initial three-vehicle platoon configuration, followed by autonomous vehicle joining through a coordinated lane-change maneuver, restoration of the desired platoon spacing, autonomous vehicle departure, and final platoon reformation. Throughout the entire sequence, vision-based lane following, LiDAR-based vehicle tracking, and LoRa-based vehicle-to-vehicle communication remain continuously active.}
\label{fig:formation_reformation}
\end{figure*}
\subsection{USRP-2901 Jammer Configuration}

To experimentally evaluate the resilience of the proposed LoRa-based V2V communication framework against intentional wireless interference, a programmable Gaussian-noise jammer was implemented using a National Instruments (NI) USRP-2901 software-defined radio (SDR). The jammer was designed to emulate practical wideband interference over the operating LoRa channel while providing complete control over the transmission parameters, including center frequency, transmit gain, output power, and signal bandwidth.



\begin{figure}[!t]
\centering
\includegraphics[width=\columnwidth]{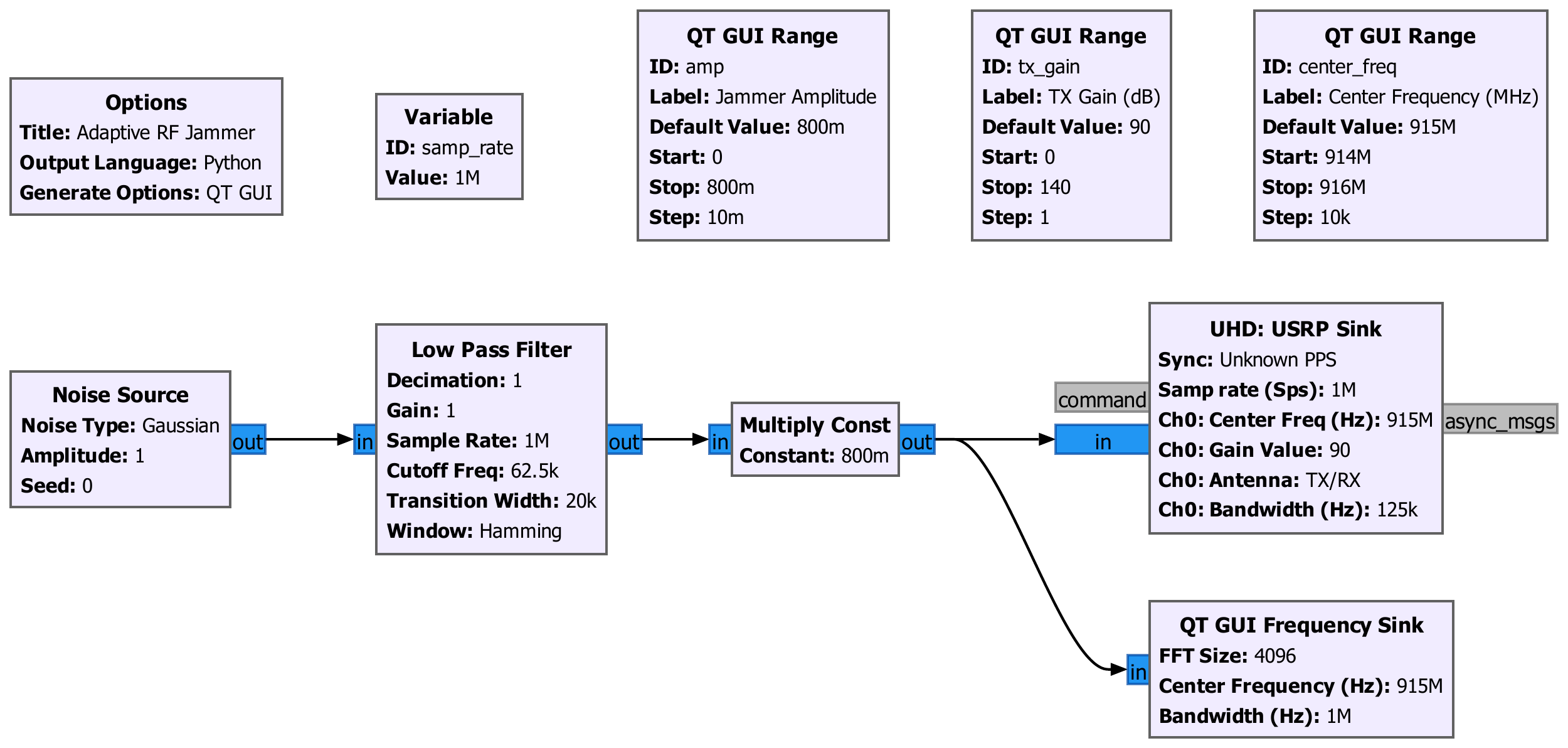}
\caption{GNU Radio Companion (GRC) flowgraph implementing the programmable Gaussian-noise jammer using the NI USRP-2901 software-defined radio. The GUI enables real-time adjustment of the jammer amplitude, transmit gain, and operating frequency during the experiments.}
\label{fig:gnuradio_jammer}
\end{figure}

The experimental jammer realizes the Gaussian-noise interference model. The jammer waveform was implemented using GNU Radio Companion (GRC)\cite{gandhiraj2014modern}, where a Gaussian noise source is first passed through a low-pass filter to control the occupied bandwidth before being amplified and transmitted through the USRP-2901. The graphical user interface (GUI) provides real-time control of the jammer amplitude, transmit gain, and center frequency, allowing different interference levels to be generated without interrupting the experiment. The complete GNU Radio implementation is shown in Fig.~\ref{fig:gnuradio_jammer}.

\begin{figure}[!t]
\centering
\includegraphics[width=\columnwidth]{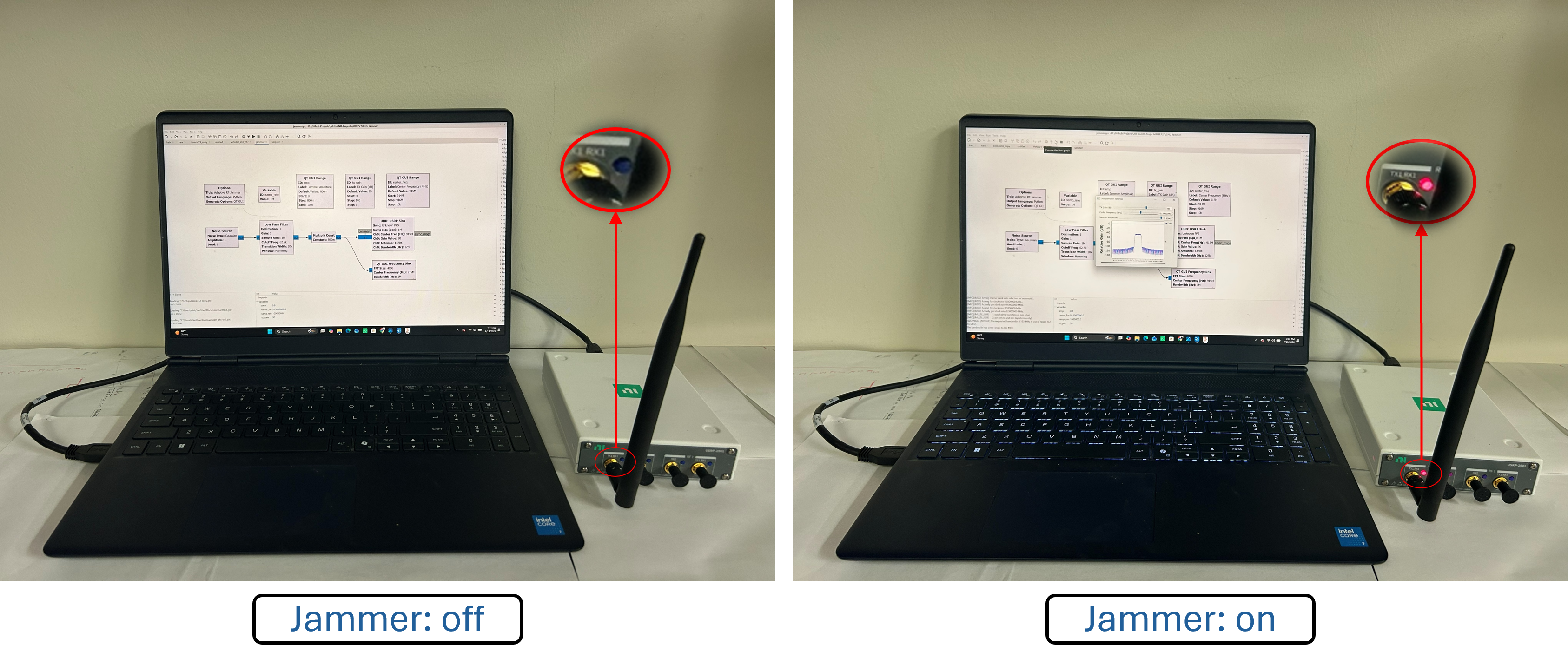}
\caption{Experimental implementation of the NI USRP-2901 Gaussian-noise jammer. The left image shows the normal communication condition (jammer OFF), whereas the right image illustrates the intentional interference condition (jammer ON).}
\label{fig:jammer_setup}
\end{figure}

The experimental jammer hardware is illustrated in Fig.~\ref{fig:jammer_setup}. The USRP-2901 is connected to a host computer executing the GNU Radio flowgraph and transmits the generated Gaussian-noise signal through a VERT900 omnidirectional antenna. Throughout the experiments, two operating conditions were considered. In the first condition, referred to as \emph{jammer OFF}, the USRP remained inactive, allowing normal LoRa communication between the platoon vehicles. In the second condition, referred to as \emph{jammer ON}, the USRP continuously transmitted Gaussian-noise interference toward the operating LoRa frequency. The onboard LED indicator provides visual confirmation of the jammer operating state during each experiment.

\begin{figure}[!t]
\centering
\includegraphics[width=\columnwidth]{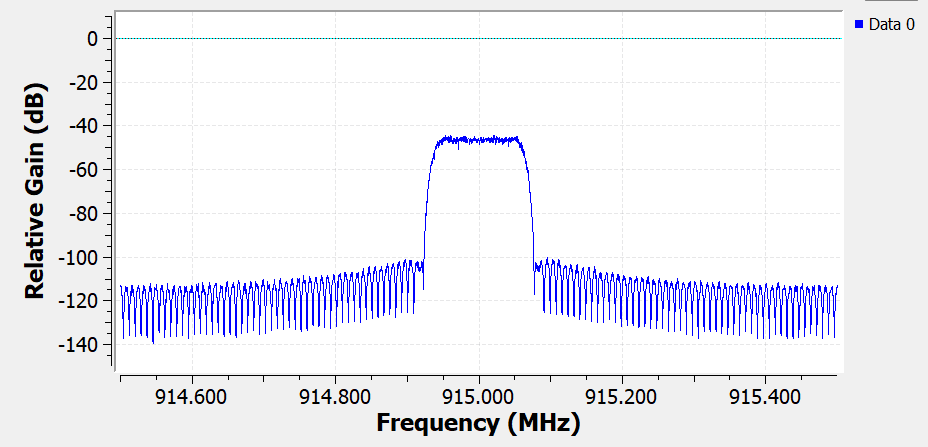}
\caption{Measured power spectrum of the NI USRP-2901 Gaussian-noise jammer centered at the operating LoRa frequency of 915~MHz.}
\label{fig:jammer_spectrum}
\end{figure}

To verify that the generated interference accurately overlaps the LoRa communication channel, the transmitted signal spectrum was monitored using the integrated GNU Radio frequency sink. The measured power spectrum is presented in Fig.~\ref{fig:jammer_spectrum}. The interference signal is centered at approximately 915~MHz, corresponding to the operating frequency of the RYLR896 LoRa transceivers\cite{malaji2024wireless}, while the low-pass filtering stage confines the majority of the jammer energy within the desired transmission bandwidth. This spectral shaping minimizes unnecessary out-of-band emissions while providing effective interference over the intended communication channel.

The programmable jammer was subsequently employed to generate repeatable wireless interference scenarios for evaluating the proposed JATNet-based wireless jammer detection algorithm and adaptive frequency-hopping mechanism. By dynamically adjusting the transmission parameters through the GNU Radio interface, multiple interference levels were produced to investigate their effects on packet delivery ratio, signal-to-noise ratio, retransmission behavior, communication latency, and the overall reliability of autonomous platoon operation.

\subsection{Vision System and Artificial Intelligence Models}
\label{subsec:vision_ai}

Artificial intelligence constitutes the core of the proposed autonomous
platooning framework. Three independent perception and intelligence
modules were developed for different system functions. First, the leader
vehicle performs vision-based lane detection to achieve autonomous road
following. Second, a YOLO-based deep-learning detector recognizes
traffic signs and generates high-level navigation commands. Third, a
JATNet deep learning model continuously analyzes wireless communication
statistics to detect intentional jamming attacks and initiate adaptive
frequency hopping.

Unlike many existing autonomous vehicle platforms that employ a single
artificial intelligence model, the proposed framework combines
traditional computer vision and deep learning into a unified embedded cyber-physical architecture. 



\subsubsection{Vision-Based Lane Detection}

Autonomous lane following is achieved using a lightweight
computer-vision algorithm executing entirely on the Raspberry Pi~5.
Unlike semantic-segmentation approaches that require powerful graphics
processors, the proposed method employs conventional image-processing
operations to reduce computational complexity while maintaining
real-time performance on embedded hardware.

Each captured RGB image is resized before undergoing grayscale
conversion, Gaussian smoothing, region-of-interest extraction, binary
thresholding, and lane boundary estimation. The lateral deviation
between the estimated lane center and the image center is subsequently
used to compute the steering command.






Since the algorithm relies entirely on conventional computer vision,
lane following requires significantly lower computational resources than
deep-learning-based lane segmentation methods while remaining suitable
for real-time embedded implementation.

\subsubsection{YOLO-Based Traffic-Sign Recognition}

Traffic-sign recognition is formulated as an object-detection problem using the YOLOv8 model. A custom dataset containing two traffic-sign classes (LEFT\_TURN and STOP) was developed and annotated, comprising 581 images, which were partitioned into 465 training images (80\%), 58 validation images (10\%), and 58 test images (10\%). The model was trained for 100 epochs with a batch size of 16 on an NVIDIA Tesla T4 GPU to achieve robust real-time detection performance. During inference, the detected traffic sign is translated into the corresponding navigation command and transmitted to the follower vehicles through the LoRa communication network, enabling synchronized and autonomous platoon navigation. 
The detected class is subsequently translated into one of the navigation
commands transmitted to the follower vehicles.

\subsubsection{JATNet-Based Wireless Jammer Detection}

Unlike traffic-sign recognition, wireless jammer detection is formulated
as a binary communication-state classification problem. During every
communication round, the leader continuously monitors the communication
quality of each active follower and constructs an engineered feature
representation from the measured wireless statistics.

The proposed JATNet utilizes two complementary feature groups. The radio-quality feature vector consists of the current RSSI, rolling
mean RSSI, rolling standard deviation of RSSI, RSSI variation, current
SNR, rolling mean SNR, rolling standard deviation of SNR, minimum recent
SNR, current RTT, rolling mean RTT, rolling standard deviation of RTT,
maximum recent RTT, RSSI trend, and SNR trend. These features capture
both the instantaneous wireless channel condition and its short-term
temporal evolution.

These features characterize the temporal evolution of the wireless
channel.

The communication-reliability feature vector consists of the ACK success
indicator, ACK failure indicator, packet-loss rate (PLR), consecutive
failure streak, link-availability indicator, RSSI missing flag, SNR
missing flag, and RTT missing flag. These features characterize the
communication reliability and packet-delivery behavior under varying
wireless conditions.
These variables describe communication reliability and packet-delivery
behavior.

The complete communication feature vector is therefore expressed as equation (\ref{eq:complete_feature_vector}).



The engineered feature vector is processed by the proposed
Jammer-Aware Two-stream Network (JATNet), which independently learns
radio-quality and communication-reliability representations before
combining them through a reliability-guided feature-gating mechanism.
The jammer probability is estimated as

\begin{equation}
p_i^{\rm jam}(k)
=
f_{\rm JATNet}
\left(
\mathbf z_i(k)
\right),
\label{eq:jatnet_prediction}
\end{equation}
where
$f_{\rm JATNet}(\cdot)$ denotes the proposed dual-stream neural network.

The binary communication state is finally obtained as equation (\ref{eq:jatnet_decision}).



\begin{table}[!t]
\caption{Artificial Intelligence Models Used in the Proposed Framework}
\label{tab:ai_models}
\centering
\begin{tabular}{|l|l|l|}
\hline
\textbf{Task} & \textbf{Model} & \textbf{Output} \\ \hline
Lane Following & Computer Vision & Lane Center \\ \hline
Traffic Sign Detection & YOLO & LEFT / STOP \\ \hline
Wireless Jammer Detection & Proposed JATNet & Normal / Jammed \\ \hline
\end{tabular}
\end{table}
\subsubsection{Embedded Real-Time Inference}

All perception algorithms execute locally on the Raspberry Pi~5 without
requiring cloud computing or external processing. Camera images are
processed sequentially by the lane-following algorithm and the YOLO
traffic-sign detector, while communication statistics are continuously
analyzed by the JATNet. Consequently, the
proposed framework achieves fully autonomous embedded operation while
maintaining real-time responsiveness during autonomous platooning.

\subsection{LoRa Communication Configuration}
\label{subsec:lora_setup}

Reliable wireless communication is fundamental to the proposed
autonomous platooning framework. All V2V
communication during autonomous operation was implemented using embedded
RYLR896 LoRa transceivers operating in the North American 915~MHz ISM
band\cite{anabi2026low}. Compared with conventional Wi-Fi communication, LoRa offers low
power consumption, long communication range, and high robustness for
embedded robotic applications.

Each vehicle was assigned a unique communication address. The leader
vehicle continuously transmitted navigation commands, whereas each
follower acknowledged every successfully received command together with
its current communication quality information. The communication
protocol therefore provided both reliable command dissemination and
continuous wireless channel monitoring.

The leader periodically broadcasts one of the following navigation
commands: FORWARD, LEFT, STOP, FORM, REFORM.








Each follower validates the received command and immediately returns an
acknowledgment packet to the leader. Besides confirming successful
reception, the acknowledgment packet also enables estimation of the
round-trip time and packet delivery ratio used later for jammer
detection.
















The packet delivery ratio is computed as

\begin{equation}
PDR
=
\frac{N_r}{N_t},
\label{eq:pdr_exp}
\end{equation}
where $N_t$ and $N_r$ denote the transmitted and successfully received
packets, respectively.

The corresponding packet loss ratio becomes

\begin{equation}
PLR
=
1-PDR.
\label{eq:plr_exp}
\end{equation}

Similarly, the communication latency is estimated through the measured
round-trip time,

\begin{equation}
RTT
=
t_{ACK}
-
t_{TX},
\label{eq:rtt_exp}
\end{equation}
where $t_{TX}$ denotes the transmission time of the leader packet and
$t_{ACK}$ denotes the reception time of the corresponding acknowledgment.

The leader continuously records RSSI, SNR, RTT, ACK status, PDR, and
PLR for every follower. These communication statistics constitute the
feature vector supplied to the JATNet jammer detector described
in Section~\ref{subsec:jammer_hopping}. The principal communication parameters employed throughout the
experiments are summarized in Table~\ref{tab:lora_parameters}.

\begin{table}[!t]
\caption{LoRa Communication Parameters}
\label{tab:lora_parameters}
\centering
\renewcommand{\arraystretch}{1.2}
\begin{tabular}{ll}
\hline
\textbf{Parameter} & \textbf{Value} \\
\hline
LoRa Module & RYLR896 \\
Operating Frequency & 915 MHz \\
Backup Frequency & 916 MHz \\
UART Baud Rate & 115200 bps \\
Network ID & 5 \\
Leader Address & 1 \\
Follower 1 Address & 2 \\
Follower 2 Address & 3 \\
Communication Mode & Point-to-Point \\
Acknowledgment & Enabled \\
Sequence Number & Enabled \\
Adaptive Frequency Hopping & Supported \\
Operating Platform & Raspberry Pi 5 \\
\hline
\end{tabular}
\end{table}

\section{Experimental Results}
\label{sec:results}

This section evaluates the performance of the proposed autonomous vehicle platooning framework through a series of real-world experiments. The evaluation investigates the effectiveness of each major system component, including traffic sign recognition, lane detection, LiDAR-based vehicle tracking, LoRa communication, JATNet-based wireless jammer detection, and adaptive frequency hopping. All experiments were conducted using the experimental platform described in Section~\ref{sec:experimental_setup} under both normal operating conditions and intentional wireless jamming.

\subsection{Traffic Sign Recognition Performance}
\label{subsec:traffic_results}

Reliable traffic sign recognition is essential for autonomous navigation because the detected traffic signs directly determine the navigation commands transmitted to the follower vehicles. To evaluate the effectiveness of the proposed vision module, the YOLO-based traffic sign detector was trained using images collected under different illumination conditions and vehicle viewpoints. The detector was designed to recognize two traffic sign classes corresponding to \emph{Left Turn} and \emph{Stop}, which are sufficient for autonomous navigation in the experimental driving environment.

\begin{figure}[!t]
\centering
\includegraphics[width=\columnwidth]{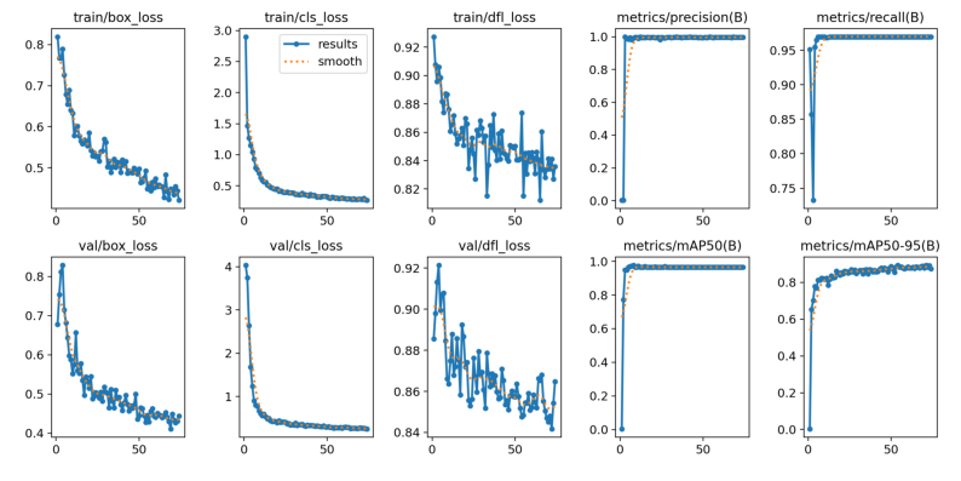}
\caption{Training performance of the proposed YOLO-based traffic sign detector showing the convergence of localization loss, classification loss, precision, recall, mAP@50, and mAP@50--95.}
\label{fig:yolo_training}
\end{figure}

Fig.~\ref{fig:yolo_training} illustrates the complete training history of the proposed detector. During training, both the localization loss and classification loss decrease steadily, indicating successful convergence of the learning process. Similarly, the validation losses closely follow the training losses throughout the optimization process without exhibiting noticeable divergence, suggesting that the trained model generalizes well to previously unseen data rather than overfitting the training dataset.

The precision and recall curves rapidly converge toward unity after the initial training epochs and remain nearly constant until the completion of training. Likewise, both the mean Average Precision at an Intersection-over-Union threshold of 0.5 (mAP@50) and the more stringent mAP@50--95 increase consistently before stabilizing, demonstrating that the detector achieves reliable localization and classification simultaneously.

\begin{figure}[!t]
\centering
\includegraphics[width=\columnwidth]{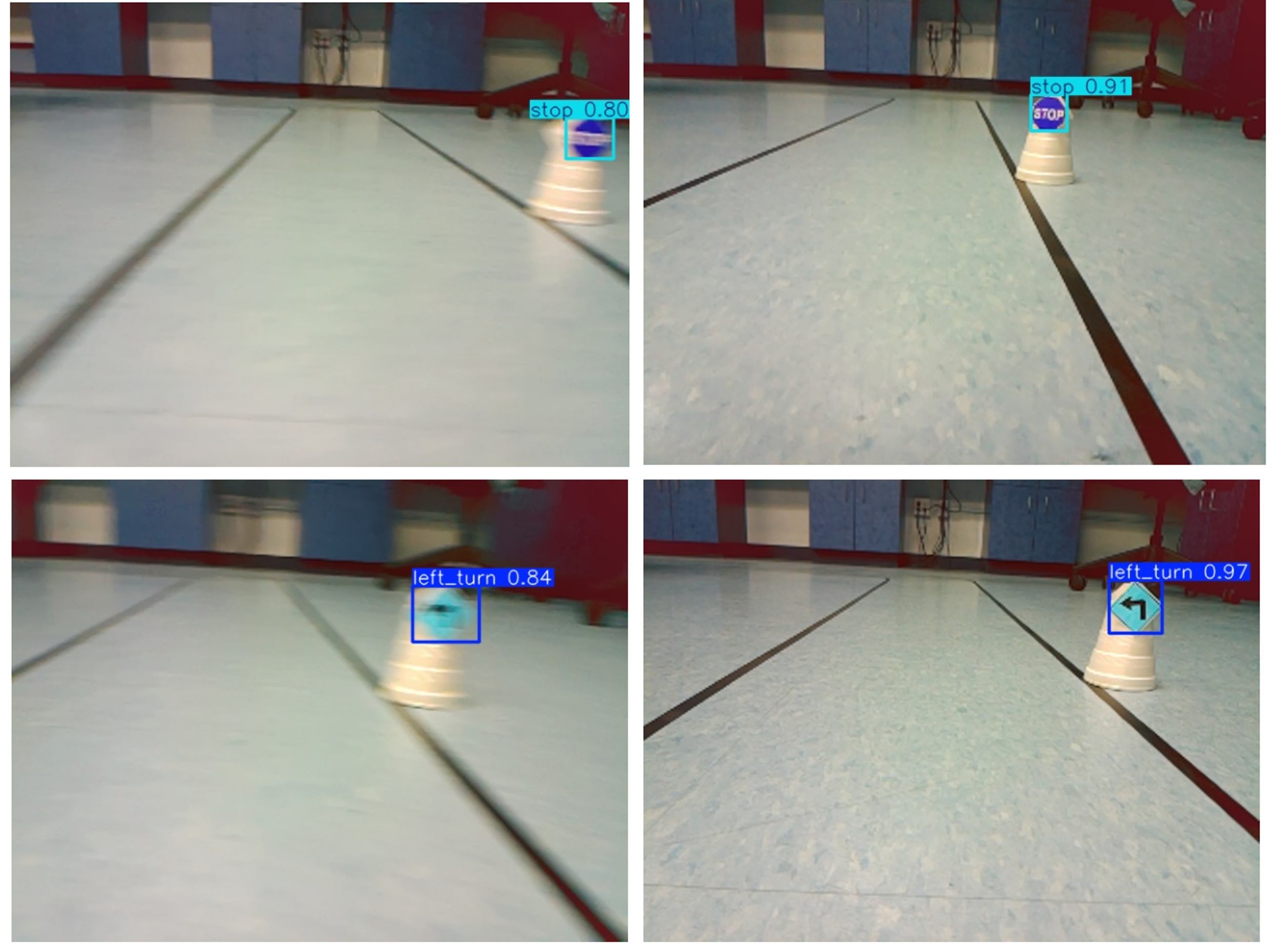}
\caption{Representative real-time traffic sign detection results obtained during autonomous driving experiments. The proposed detector successfully recognizes Stop and Left Turn traffic signs with high confidence under different viewpoints.}
\label{fig:yolo_testing}
\end{figure}

The trained detector was subsequently deployed on the leader vehicle for real-time autonomous driving experiments. Representative detection examples are presented in Fig.~\ref{fig:yolo_testing}. The detector successfully recognizes Stop and Left Turn traffic signs with high confidence while maintaining stable localization under different viewing distances and camera perspectives.

The experimental results further demonstrate that the proposed detector remains robust despite moderate changes in illumination, viewing angle, and background clutter. Because only the leader vehicle performs vision-based perception, accurate sign recognition ensures that appropriate navigation commands are generated and broadcast to the follower vehicles through the LoRa communication network. Consequently, the overall platoon behavior directly depends on the reliability of this perception module.

\subsection{Vision-Based Lane Detection Performance}
\label{subsec:lane_results}

Lane following constitutes the primary navigation mechanism of the leader vehicle throughout the autonomous platooning experiments. Unlike learning-based lane detection approaches, the proposed framework employs a computationally efficient computer vision pipeline based on color segmentation, perspective transformation, lane boundary extraction, and polynomial curve fitting. This design significantly reduces computational complexity while maintaining robust real-time performance on the embedded Raspberry Pi~5 platform.

\begin{figure}[!t]
\centering
\includegraphics[width=\columnwidth]{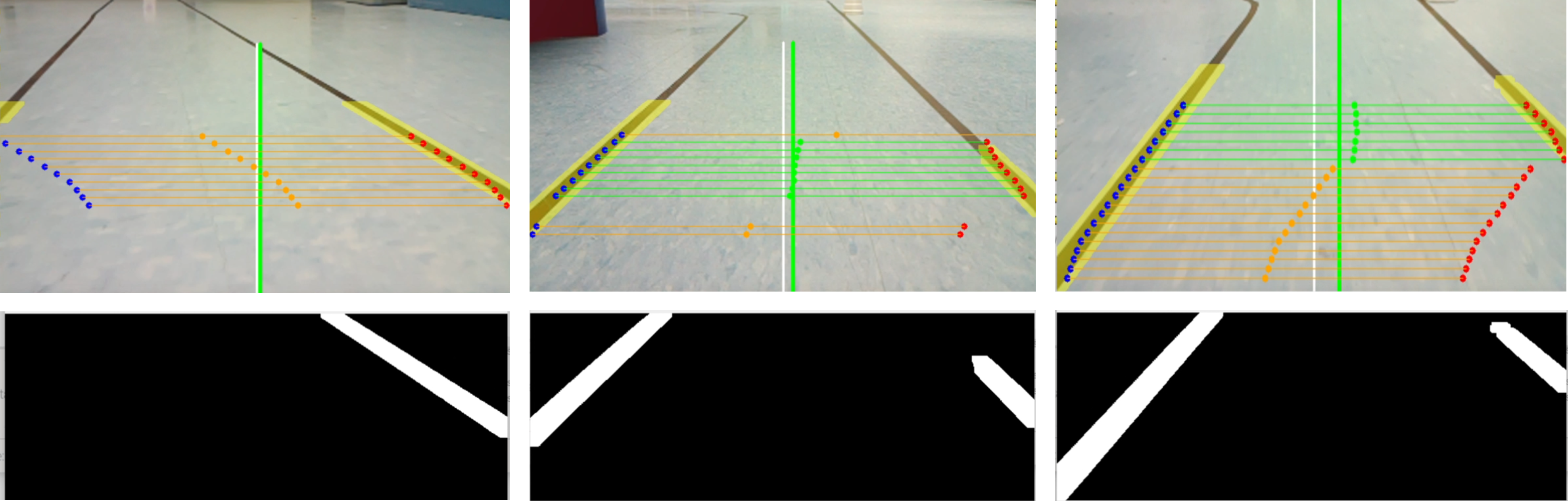}
\caption{Representative lane detection results under different roadway conditions. The upper row illustrates the original camera images with detected lane boundaries and fitted lane trajectories, whereas the lower row presents the corresponding binary lane segmentation masks used for navigation.}
\label{fig:lane_detection}
\end{figure}

Representative lane detection results obtained during autonomous driving are illustrated in Fig.~\ref{fig:lane_detection}. The first row presents the original camera images together with the detected lane boundaries, estimated lane center, and fitted lane trajectories. The second row illustrates the corresponding binary lane masks generated after image preprocessing.

The experimental results demonstrate that the proposed algorithm successfully detects both left and right lane boundaries under different roadway geometries, including straight roads and curved lane segments. The polynomial fitting procedure produces smooth lane trajectories, enabling accurate estimation of the lane centerline even when the visible lane markings occupy only a limited portion of the camera image.

The generated binary masks effectively suppress background regions while preserving the dominant lane markings, resulting in reliable feature extraction for subsequent lane fitting. This preprocessing stage substantially improves the robustness of the navigation algorithm by reducing the influence of floor texture variations and background artifacts.

The estimated lane center is continuously supplied to the steering controller of the leader vehicle, allowing smooth lateral corrections throughout the driving experiments. Stable lane following by the leader vehicle consequently provides a reliable trajectory reference for the follower vehicles, which subsequently maintain platoon formation through LiDAR-based front-vehicle tracking rather than performing independent lane detection.

\subsection{LiDAR-Based Vehicle Tracking Performance}
\label{subsec:lidar_results}

Accurate front-vehicle tracking is essential for maintaining stable platoon formation and preventing collisions during autonomous driving. Unlike the leader vehicle, which relies on vision-based lane following, the follower vehicles employ a two-dimensional LiDAR sensor to continuously estimate the relative position, orientation, and width of the immediately preceding vehicle. These measurements are subsequently used by the steering and speed controllers to maintain the desired longitudinal spacing while compensating for trajectory variations of the leading vehicle.

\begin{figure}[!t]
\centering
\includegraphics[width=\columnwidth]{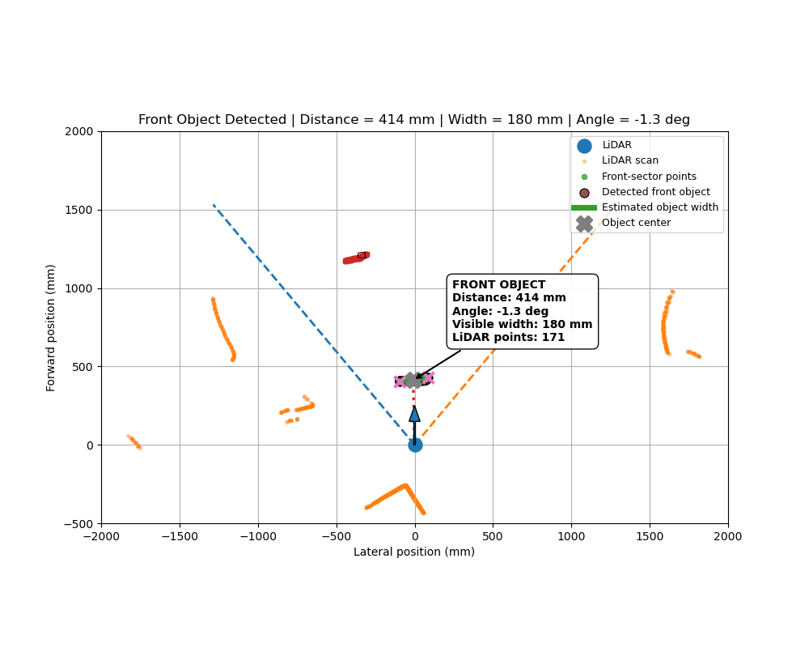}
\caption{Real-time LiDAR-based front vehicle detection showing the detected target, estimated object center, object width, and relative distance used for autonomous vehicle following.}
\label{fig:lidar_detection}
\end{figure}

Representative LiDAR measurements obtained during the experiments are presented in Fig.~\ref{fig:lidar_detection}. The figure illustrates the raw LiDAR point cloud together with the detected front object, estimated object center, visible object width, and calculated distance from the follower vehicle. The proposed detection algorithm successfully isolates the target vehicle from surrounding environmental reflections by applying angular filtering, point clustering, and geometric consistency verification.

During real-world experiments, the proposed LiDAR processing algorithm consistently detected the preceding vehicle while suppressing background objects located outside the forward sensing region. The estimated target width remained sufficiently stable even when the vehicle orientation changed slightly during turning maneuvers, enabling reliable identification of the front vehicle throughout the experiments.

The continuously estimated object distance was directly supplied to the longitudinal controller of each follower vehicle. As the inter-vehicle distance decreased, the controller gradually reduced the driving speed to preserve a safe following distance. Conversely, when the distance increased, the controller smoothly accelerated the vehicle until the desired platoon spacing was restored. This closed-loop control strategy enabled smooth vehicle following without oscillatory motion or abrupt braking.

The successful operation of the LiDAR tracking module ensured that both follower vehicles maintained stable platoon formation while accurately following the trajectory generated by the leader vehicle. Consequently, the proposed perception architecture effectively separates global navigation from local vehicle following, thereby reducing computational complexity while preserving reliable autonomous operation.

\subsection{LoRa Communication Performance}
\label{subsec:lora_results}

Reliable wireless communication is a fundamental requirement for cooperative autonomous platooning because all navigation commands, synchronization messages, acknowledgments, and platoon-management packets are exchanged through the LoRa communication network. To evaluate the communication performance of the proposed framework, multiple experiments were conducted under both normal operating conditions and intentional wireless jamming.

\begin{figure}[!t]
\centering
\includegraphics[width=\columnwidth]{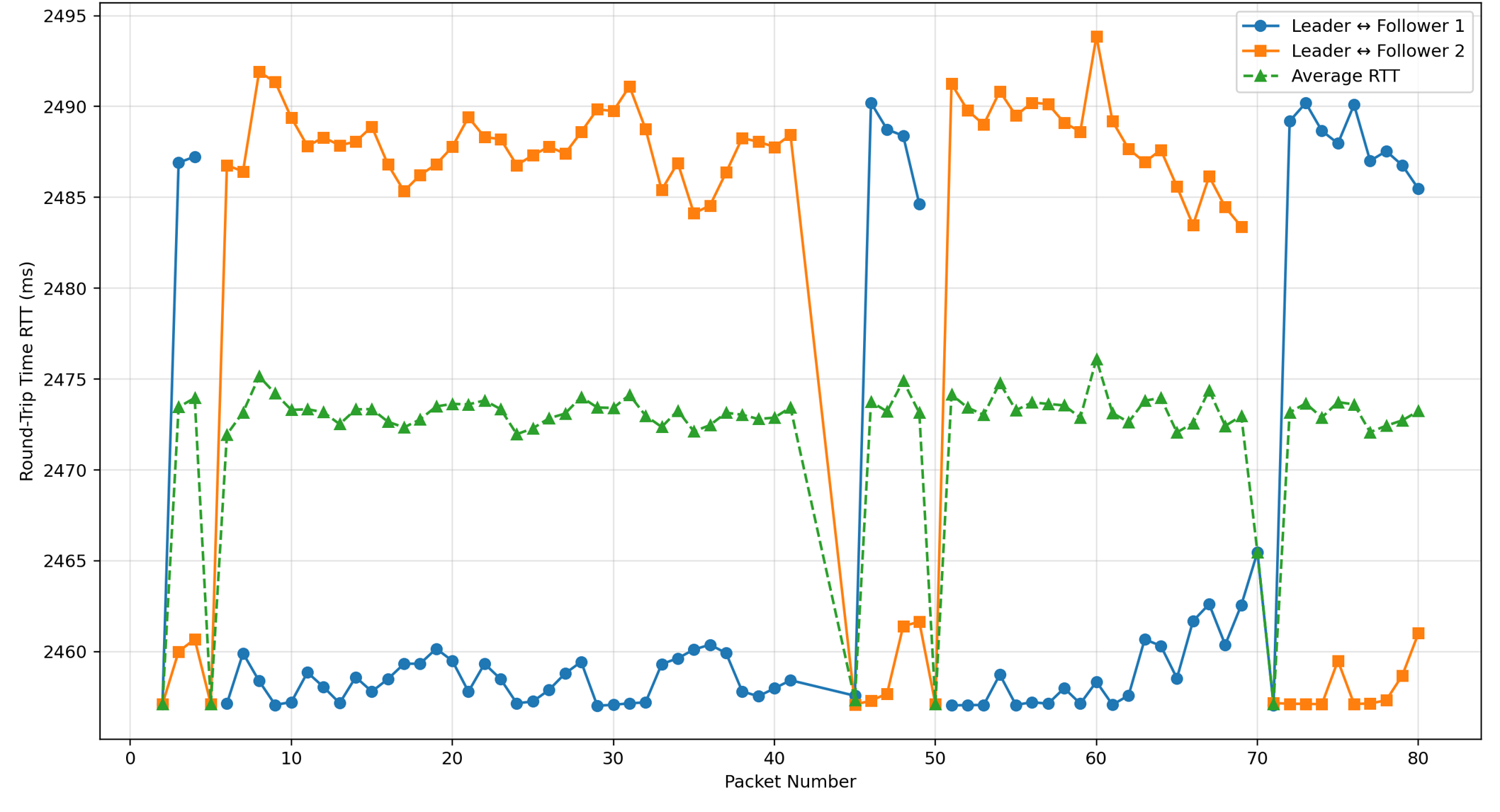}
\caption{Measured communication latency (RTT) between the leader vehicle and both follower vehicles during autonomous platooning experiments.}
\label{fig:rtt}
\end{figure}

Fig.~\ref{fig:rtt} illustrates the measured communication latency expressed as the round-trip time (RTT) between the leader vehicle and both follower vehicles. Throughout normal operation, the communication latency remains relatively stable for both communication links, demonstrating the reliability of the embedded LoRa communication architecture. Minor RTT fluctuations are primarily caused by channel access delays and normal wireless propagation variations rather than communication failures.

Although small transient latency variations are observed, an intentional jamming event is detected at packet 43, causing a brief communication failure. The communication subsequently recovers, and both links remain highly stable, indicating successful packet transmission and acknowledgment under normal operating conditions. The average RTT remains nearly constant throughout most of the experiment, demonstrating that the proposed communication protocol provides deterministic message exchange suitable for real-time autonomous vehicle coordination.

\begin{figure}[!t]
\centering
\includegraphics[width=\columnwidth]{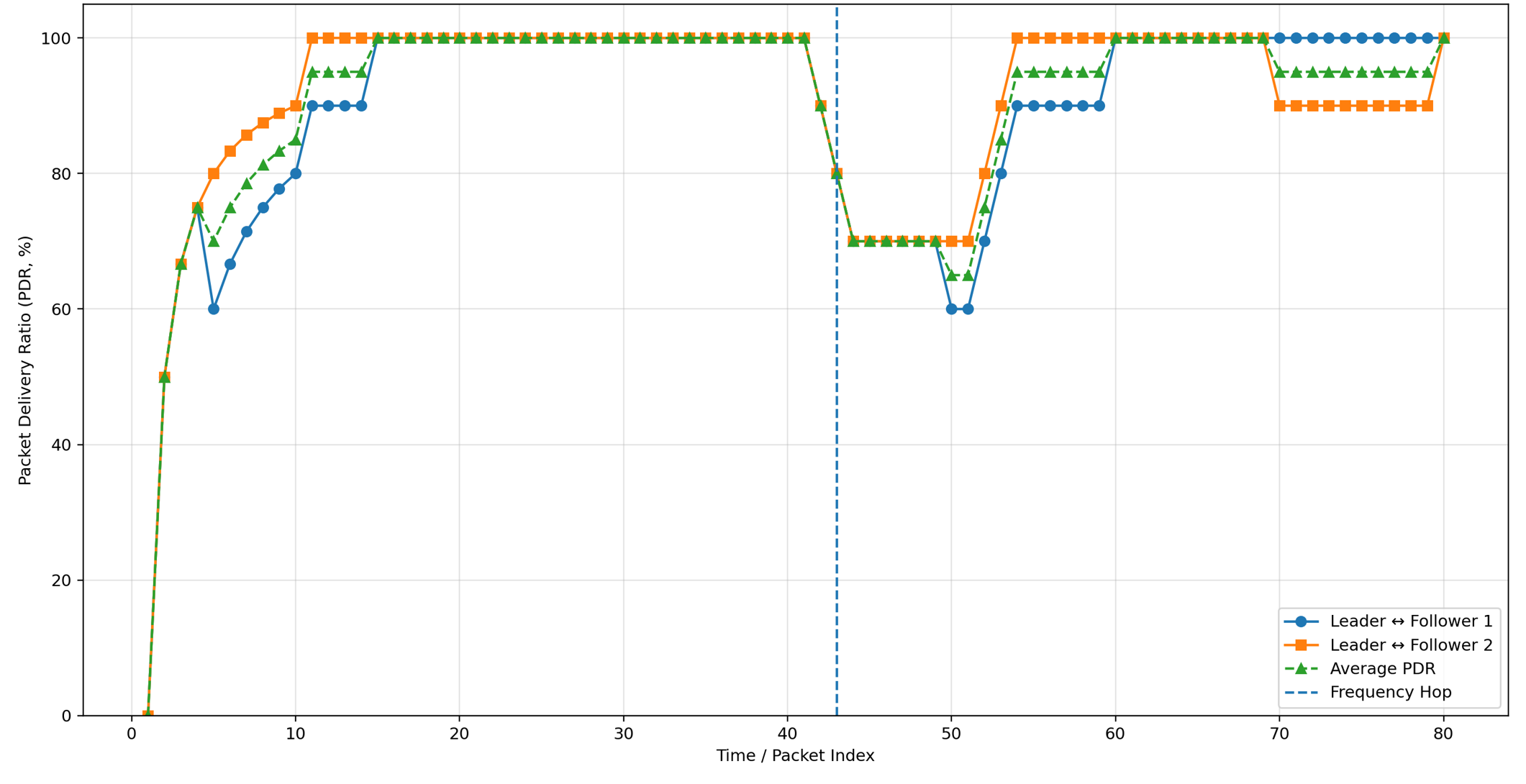}
\caption{Packet delivery ratio measured during normal communication, wireless jamming, and adaptive frequency hopping. The vertical dashed line indicates the activation of the frequency-hopping mechanism.}
\label{fig:pdr}
\end{figure}

The packet delivery ratio (PDR) measured during the communication experiments is presented in Fig.~\ref{fig:pdr}. Before the jammer is activated, the packet delivery ratio gradually converges toward approximately 100\% for both follower vehicles, indicating reliable communication after the initial synchronization stage.

When intentional wireless interference is introduced, a temporary degradation in communication quality is observed as the packet delivery ratio decreases. The reduction results from packet collisions and acknowledgment failures caused by the Gaussian-noise jammer operating on the primary communication channel. Nevertheless, the degradation remains temporary because the proposed jammer detection framework rapidly identifies the abnormal communication behavior and initiates adaptive frequency hopping.

Immediately after the frequency-switching event indicated by the vertical dashed line, communication rapidly recovers and the packet delivery ratio returns to nearly 100\% for both follower vehicles. The experimental results therefore demonstrate that the proposed communication framework is capable of maintaining reliable autonomous vehicle coordination even under intentional wireless interference.

The combined RTT and PDR measurements indicate that the proposed LoRa communication protocol provides robust wireless communication suitable for autonomous platooning. Under normal operating conditions, communication remains highly reliable with low latency and nearly perfect packet delivery. More importantly, when wireless jamming temporarily degrades communication performance, the adaptive mitigation strategy restores reliable communication within a short period, thereby minimizing disruption to autonomous vehicle operation.

\subsection{JATNet-Based Jammer Detection and Adaptive Frequency Hopping}
\label{subsec:jammer_results}

The primary objective of the proposed communication framework is not only
to accurately detect wireless jamming attacks but also to restore
reliable communication through adaptive frequency hopping before the
communication degradation affects autonomous platoon operation. To
evaluate this capability, controlled experiments were conducted under
both normal communication and intentional Gaussian-noise interference
generated by the NI USRP-2901 software-defined radio.

\begin{figure}[!t]
\centering
\includegraphics[width=\columnwidth]{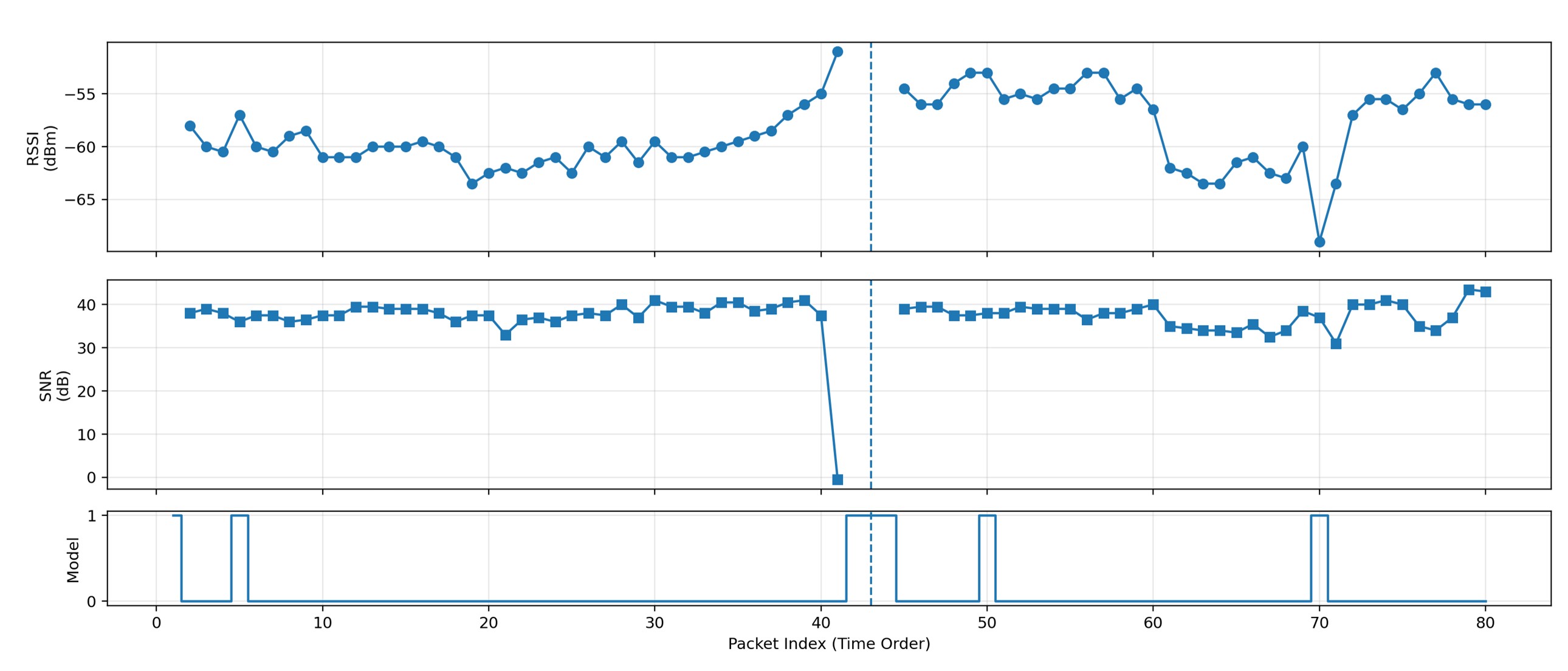}
\caption{Temporal evolution of the communication measurements collected by the leader vehicle from the active follower during autonomous platooning. The leader continuously monitors RSSI, SNR, and the output of the proposed JATNet model to identify wireless jamming and trigger adaptive frequency hopping. The dashed vertical line indicates the frequency-switching instant.}
\label{fig:jammer_timeline}
\end{figure}

Fig.~\ref{fig:jammer_timeline} illustrates the temporal evolution of the
communication measurements collected by the leader vehicle from
the active follower during real-time platoon operation. Specifically,
the leader continuously monitors the received signal strength indicator
(RSSI), signal-to-noise ratio (SNR), and the binary prediction generated
by the proposed JATNet jammer detector. These measurements constitute
the primary communication indicators used by the leader to determine the
wireless channel condition and decide whether adaptive frequency hopping
should be initiated.


During normal communication, both RSSI and SNR remain relatively stable,
indicating a reliable LoRa communication channel. At approximately
packet index 43, intentional Gaussian-noise interference is introduced,
causing an immediate degradation of the wireless channel. As shown in
Fig.~\ref{fig:jammer_timeline}, the measured RSSI decreases while the SNR
experiences a significant drop owing to the injected interference.
Consequently, the communication statistics deviate from their normal
operating patterns.

The proposed JATNet continuously analyzes the engineered communication
feature vector extracted from these measurements. Once the learned
decision boundary identifies the communication state as jammed, the
model outputs a positive jammer prediction, as illustrated in the bottom
subplot of Fig.~\ref{fig:jammer_timeline}. Following multiple consecutive
positive detections, the leader vehicle initiates adaptive frequency
hopping, simultaneously switching both the leader and follower nodes
from the primary communication channel (915~MHz) to the backup channel
(916~MHz)\cite{rahman2017development}.

The effectiveness of the recovery mechanism is further demonstrated by
Figs.~\ref{fig:rtt} and~\ref{fig:pdr}, where the communication latency
and packet delivery ratio rapidly recover after channel switching.
Together, these results demonstrate that the proposed JATNet can detect
wireless jamming in real time and enable prompt adaptive frequency
hopping, thereby maintaining reliable inter-vehicle communication during
autonomous platooning.

\begin{figure}[!t]
\centering
\includegraphics[width=\columnwidth]{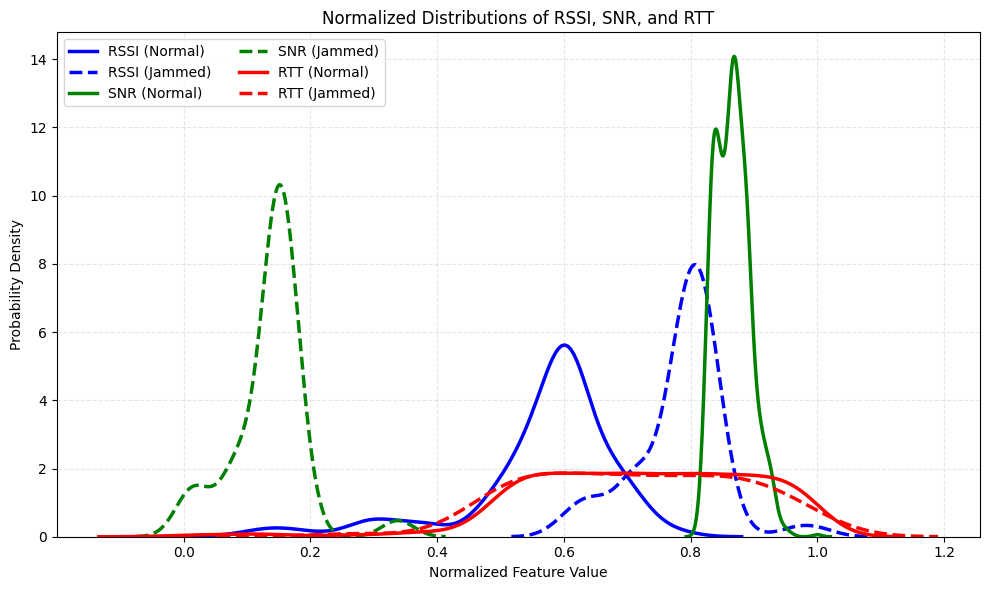}
\caption{Temporal evolution of the communication measurements collected by the leader vehicle from the active follower during autonomous platooning. The leader continuously monitors RSSI, SNR, and the output of the proposed JATNet model to detect wireless jamming and trigger adaptive frequency hopping. The dashed vertical line indicates the frequency-switching instant.}
\label{fig:rssi_snr}
\end{figure}

To further investigate the discriminative capability of the communication
features, the normalized probability distributions of RSSI, SNR, and RTT
under normal and jammed communication conditions are illustrated in
Fig.~\ref{fig:rssi_snr}. The distributions demonstrate that the proposed
communication features exhibit distinct statistical characteristics for
the two operating conditions. In particular, the SNR distribution
undergoes the largest shift under intentional Gaussian-noise jamming,
while the RSSI distribution also exhibits a noticeable displacement
toward degraded signal conditions. Although the RTT distributions show
partial overlap, they still provide complementary temporal information
that assists in distinguishing transient communication degradation from
persistent wireless interference. The observed distribution differences
confirm that the selected communication features provide sufficient
discriminative information for reliable jammer detection. Rather than
relying on a single threshold, the proposed JATNet jointly exploits the
nonlinear relationships among these features, resulting in robust
classification under varying wireless channel conditions.

\begin{figure}[!t]
\centering
\includegraphics[width=\columnwidth]{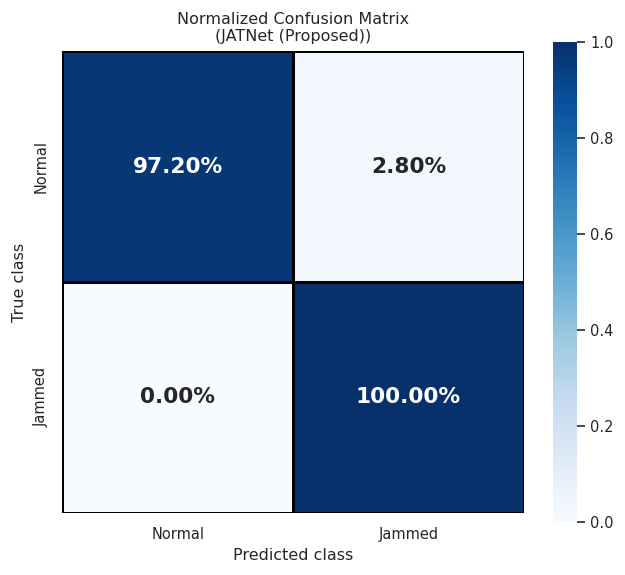}
\caption{Normalized confusion matrix of the proposed JATNet.}
\label{fig:confusion}
\end{figure}

The classification performance of the proposed jammer detector is summarized by the normalized confusion matrix presented in Fig.~\ref{fig:confusion}. The proposed model correctly classifies all jammed communication samples while achieving a normal communication recognition accuracy exceeding 97\%. Only a very small fraction of normal packets are incorrectly classified as jammed, resulting in an extremely low false alarm rate. More importantly, no jammed samples are misclassified as normal, ensuring that wireless interference is consistently detected before prolonged communication degradation occurs.

\begin{figure}[!t]
\centering
\includegraphics[width=\columnwidth]{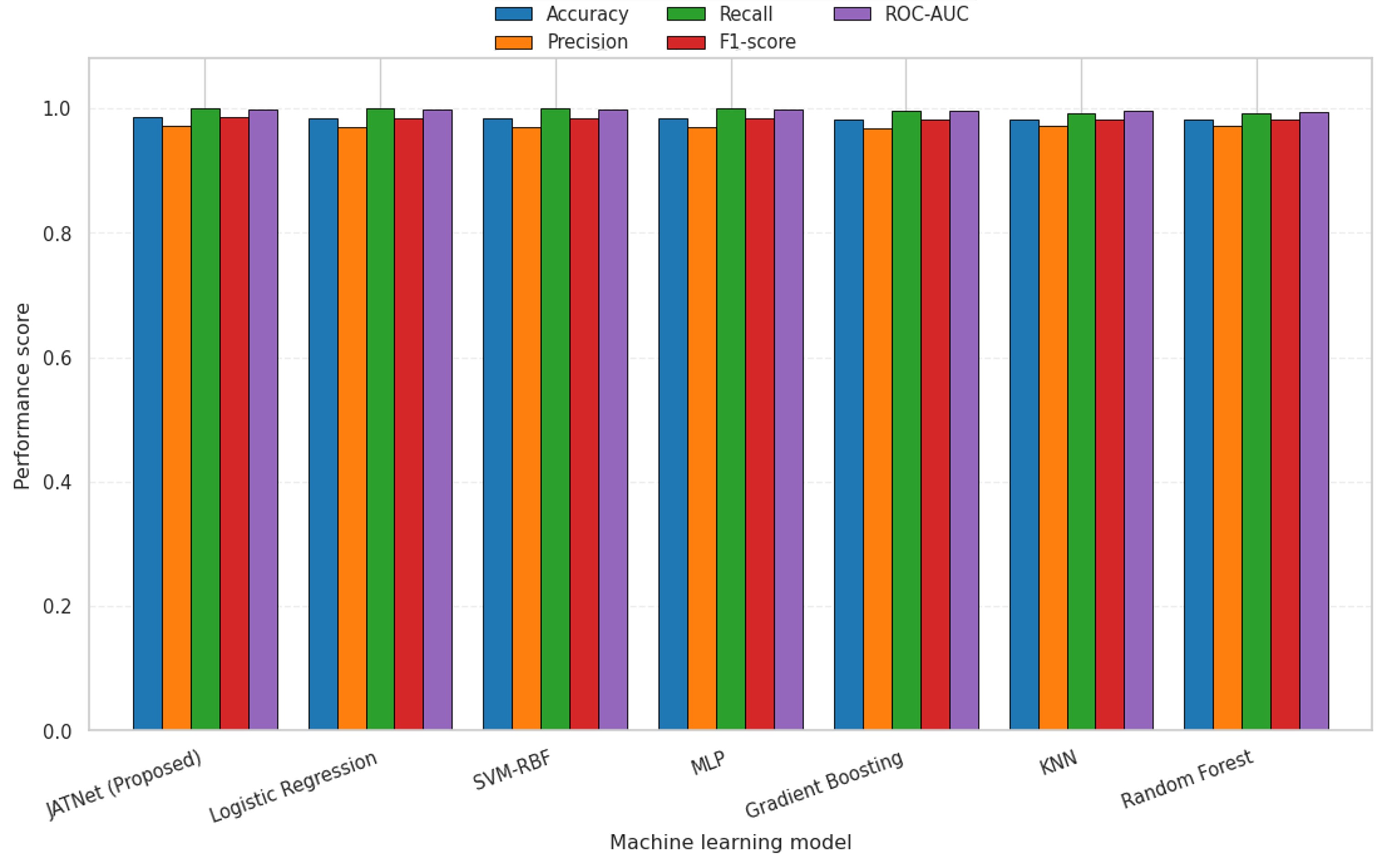}
\caption{Performance comparison of different machine-learning models for jammer detection using accuracy, precision, recall, F1-score, and ROC-AUC.}
\label{fig:model_compare}
\end{figure}

Finally, the proposed jammer detector is compared with several widely used machine-learning algorithms, including Logistic Regression, Support Vector Machine with Radial Basis Function (SVM-RBF), Multi-Layer Perceptron (MLP), Gradient Boosting, k-Nearest Neighbor (KNN), and Random Forest. The comparative results are presented in Fig.~\ref{fig:model_compare}.

All evaluated algorithms achieve relatively high performance because the collected communication features provide strong discrimination between normal and jammed operating conditions. Nevertheless, the proposed model consistently provides the best overall balance among accuracy, precision, recall, F1-score, and ROC-AUC while maintaining zero missed jammer detections in the experimental evaluation. This characteristic is particularly important for autonomous platooning because missed jammer detections may prevent timely frequency hopping and consequently lead to communication failures between cooperative vehicles.

The data are well separated only for the controlled experimental scenario used in this study. In real-world vehicular networks, communication conditions continuously change due to fading, mobility, interference, and different jamming behaviors. AI is used not because the current dataset is difficult to classify, but because it can generalize to unseen conditions, jointly analyze multiple communication features, adapt to new environments through retraining, and provide a scalable solution for future deployment where simple thresholds may fail.

Overall, the experimental results demonstrate that the proposed communication framework successfully integrates JATNet-based wireless jammer detection with adaptive frequency hopping. Rather than merely identifying the presence of wireless interference, the proposed system autonomously restores reliable communication by switching all platoon vehicles to an interference-free channel. Consequently, stable packet delivery, low communication latency, and uninterrupted autonomous platoon operation are maintained even in the presence of intentional wireless jamming.


\section{Discussion}
\label{sec:discussion}

The experimental results demonstrate that the proposed AI-enabled cyber-physical framework successfully integrates autonomous perception, reliable LoRa communication, intelligent wireless jammer detection, adaptive frequency hopping, and dynamic platoon management within a unified embedded system. Unlike many existing platooning studies that address perception, communication, or cybersecurity independently, the proposed framework enables these components to operate cooperatively in real time on low-cost Raspberry Pi-based robotic vehicles. The successful integration of multiple AI modules together with distributed vehicle coordination confirms the feasibility of implementing secure autonomous platooning on resource-constrained embedded platforms.

The experiments further highlight that reliable communication is equally as important as vehicle perception for maintaining stable platoon operation. Although the proposed perception modules accurately perform lane following, traffic-sign recognition, and LiDAR-based predecessor tracking, intentional wireless interference immediately degrades communication quality and affects cooperative vehicle coordination. The proposed JATNet addresses this challenge by jointly learning radio-quality and communication-reliability features rather than relying on individual communication measurements or manually selected thresholds. Coupling intelligent jammer detection with adaptive frequency hopping enables the platoon to rapidly recover communication following persistent interference, thereby improving overall system robustness under adverse wireless environments.

Another important advantage of the proposed framework is its support for dynamic platoon formation and reformation. The implemented joining and leaving protocol continuously updates communication topology and predecessor-following relationships while preserving platoon connectivity and safe vehicle spacing. Consequently, the framework is capable of adapting to changing traffic scenarios without interrupting cooperative vehicle operation, making it more suitable for practical intelligent transportation applications than fixed-topology platooning approaches.

Although the proposed framework demonstrates promising performance, several limitations remain. The current implementation is validated using three Raspberry Pi-based robotic vehicles operating over two LoRa channels under a single Gaussian-noise jamming source. Future work will investigate larger platoons, decentralized communication architectures, intelligent channel-selection strategies, and more sophisticated wireless attack models to further improve scalability, communication resilience, and deployment in real-world autonomous transportation systems.

\section{Conclusion}
\label{sec:conclusion}

This paper proposed a unified AI-enabled cyber-physical framework for autonomous vehicle platooning that integrates intelligent perception, reliable LoRa communication, dynamic platoon management, wireless jammer detection, and adaptive frequency hopping within a distributed embedded system. A lightweight Jammer-Aware Two-stream Network (JATNet) was developed to jointly learn radio-quality and communication-reliability features for accurate real-time jammer detection. The proposed framework was implemented on Raspberry Pi-based autonomous robotic vehicles and experimentally evaluated under both normal communication and intentional wireless jamming generated by an NI USRP-2901 software-defined radio. Experimental results demonstrated reliable autonomous navigation, stable LiDAR-based predecessor tracking, successful dynamic platoon reconfiguration, accurate jammer detection, and rapid communication recovery through adaptive frequency hopping. These results demonstrate the feasibility of integrating perception, communication, cybersecurity, and platoon management into a practical low-cost autonomous vehicle platform. Future work will focus on larger platoons, decentralized coordination, intelligent channel selection, and more advanced wireless attack scenarios.

\vspace{11pt}




\bibliographystyle{IEEEtran}
\bibliography{references}

\vfill

\end{document}